\documentclass{aa}

\usepackage{graphicx}

\usepackage{txfonts}

\usepackage[colorlinks]{hyperref}
\hypersetup{
     colorlinks=true,
     linkcolor=blue,
     filecolor=blue,
     citecolor =blue,      
     urlcolor=blue,
     }

\newcommand{\T}{$T_{\rm eff}$}
\newcommand{\g}{log($g$)}

\newcommand{\vrad}{{\sl $V_{\rm R}$}}
\newcommand{\vz}{{\sl $V_{\rm Z}$}}
\newcommand{\vphi}{{\sl $V_{\phi}$}}
\providecommand{\gaia}{\textit{Gaia}}
\providecommand{\gdr}[1]{\textit{Gaia}~DR{#1}}
\providecommand{\gedr}[1]{\textit{Gaia}~eDR{#1}}

\usepackage{amsmath}	
\usepackage{amssymb}
\usepackage{listings}
\usepackage{gensymb}

\begin{document}

   \title{Galactic streaming motions \\ across different stellar populations in Gaia DR4}

   \author{
E. Poggio \inst{1} \and
R. J. J. Grand \inst{2} \and
S. Khanna\inst{1} \and
R. Drimmel\inst{1}  \and
R. Bieri\inst{3} \and
F. Fragkoudi\inst{4} \and \\
F. A. G\'omez\inst{5} \and
R. Pakmor\inst{6} \and
C. M. Simpson\inst{7} \and
F. van de Voort\inst{8}}

   \institute{
   INAF - Osservatorio Astrofisico di Torino, via Osservatorio 20, 10025 Pino Torinese (TO), Italy\\ 
              \email{eloisa.poggio@inaf.it} \and
    Astrophysics Research Institute, Liverpool John Moores University, 146 Brownlow Hill, Liverpool, L3 5RF, UK 
    \and
    Institut f\"{u}r Astrophysik, Universit\"{a}t Z\"{u}rich, Winterthurerstrasse 190, 8057 Z\"{u}rich, Switzerland \and
    Institute for Computational Cosmology, Department of Physics, Durham University, South Road, Durham DH1 3LE, UK \and
    Departamento de Astronomía, Universidad de La Serena, Av. Juan Cisternas 1200 Norte, La Serena, Chile\and
    Max-Planck-Institut f\"{u}r Astrophysik, Karl-Schwarzschild-Str. 1, D-85748, Garching, Germany \and 
    Argonne Leadership Computing Facility, Argonne National Laboratory, 9700 S Cass Ave., Lemont, IL 60439, USA \and
    Cardiff Hub for Astrophysics Research and Technology, Department of Physics and Astronomy, School of Physical, Chemical and
Environmental Sciences, Cardiff University, Queen’s Buildings, Cardiff CF24 3AA, UK
    }

\date{Received XXX; accepted XXX}

  \abstract{

    We investigate the kinematics of two distinct samples of young and old giant stars across the Galactic disc using Gaia Data Release 4. The obtained maps exhibit significant streaming motions, apparent in both stellar populations. The maps of the Galactic azimuthal velocity $V_{\phi}$ reveal systematic variations (enhancements and dips) as a function of Galactocentric radius and azimuth. Projected onto the Galactic plane, these manifest as arch-like features spanning at least 4 to 8 kpc in length with a typical radial wavelength of $\sim$ 2 kpc, and amplitude $\sim$ 5 km/s. The observed arch-like $V_{\phi}$ features exhibit no clear correspondence with the spiral structure of the Milky Way, as the degree of overlap strongly depends on the adopted spiral arm model or map. We compare the observed Gaia DR4 maps with high-resolution cosmological magnetohydrodynamic simulations of Milky Way-mass spiral disc galaxies taken from the Auriga Superstars suite, considering two simulated galaxies with different formation histories. The alternating pattern observed in the azimuthal velocities from Gaia DR4 is discrepant with the maps of a simulated galaxy with a strong tidal interaction (leading to clear kinematic density waves), whereas the amplitude and wavelength of the observed motions are more similar to a simulated galaxy which is relatively undisturbed at late times, and exhibits a coherent but complex spiral structure.
 
   }




   \maketitle


\section{Introduction}
\label{sec:introduction}

Understanding the physical mechanisms governing the secular evolution of galactic discs remains a fundamental challenge in modern astrophysics. At the heart of this complexity lies the debated dynamical nature of spiral arms for which several mechanisms have been proposed \citep[see the reviews by][]{Dobbs2014,2022ARA&A..60...73S,Hunt2026,Kawata2026}. For example, classical density wave theory assumes that spiral arms are long-lived waves that rotate rigidly around the galaxy \citep{LinShu1964,1996ssgd.book.....B}. In contrast, spiral arms arising in $N$-body simulations are often seen to be transient, recurring features, and are described as dynamic or co-rotating with disc material \citep[e.g.][]{SC84,WBS11,GKC11,Baba2013,RocaFabrega2013}, perhaps driven by local gravitational instabilities and swing amplification \citep{Toomre1969,fouvry:2015}. These transient spirals have been interpreted also as the superposition of multiple density wave modes that rotate at different angular speeds around the galaxy \citep{2014ApJ...785..137S}.

This theoretical picture becomes even more challenging in barred galaxies, where the central bar acts as a major driver of internal secular evolution. While the bar is primarily expected to drive gas inflows toward the galactic center and reshape the inner stellar distribution, its dynamical influence also extends into the outer disc exciting spiral structure \citep[perhaps even driving manifold spirals, e.g.][]{RG07,A12a}, driving radial migration via resonance overlap, and redistributing angular momentum out to the Outer Lindblad Resonance \citep{2002MNRAS.336..785S,Minchev:2010,2020ApJ...896...15F,Khoperskov:2020}. As a result, disentangling intrinsic spiral instabilities from bar-driven perturbations becomes exceedingly difficult, frequently leading to degeneracies when attempting to infer the underlying disc kinematics from morphological data alone.

To break these degeneracies, it is essential to examine the kinematic imprints of non-axisymmetric structures, whose large-scale streaming motions in stellar and gaseous velocity fields offer a key diagnostic of disc dynamics. These streaming motions arise because, rather than following purely circular orbits, stars and gas respond to the gravitational perturbations of bars and spiral arms by developing systematic radial and azimuthal velocity deviations. Measuring the properties of these non-circular flows (e.g. amplitude, orientation, radial extent, symmetry) provides direct constraints on the strength of the underlying gravitational potential and the physical nature of the spiral perturbations themselves.

The velocity field in the Milky Way disc has been explored on ever-increasing scales, from around the solar neighbourhood out to several kpc into the extremities of the disc. In the pre-\textit{Gaia} era, studies relied on distance tracers such as red clump stars to map out the kinematics in the Galaxy. Earlier works found non-negligible streaming motion on large scales in the galactic disc, with notable differences above and below the galactic plane \citep{2012ApJ...750L..41W,Carlin:2013,Williams:2013}. If the Galaxy were perfectly axisymmetric and in dynamical equilibrium one would expect negligible velocity fluctuations in the residual field. Instead, the power spectrum of the residual field suggests the presence of streaming motion of up to 10 km/s and on large scales ($\sim$2.5 kpc), with the highest amplitude in the galactocentric radial component \vrad{}, and non-negligible contributions in the (\vphi,\vz) components  \citep{bovy2015,2019MNRAS.482.4215K,Khanna:2023, Vislosky:2024}. The discovery by \cite{Antoja:2018} of the phase-spiral---signature of a galaxy relaxing from a disturbed state---made it clear that the Milky Way is far from being in dynamical equilibrium and so satellite perturbations such as those from the Sagittarius dwarf galaxy (Sgr) can also drive in-plane streaming motions \citep{2009MNRAS.396L..56M,2012MNRAS.423.3727G,2012MNRAS.419.2163G,2026A&A...715A.128D}, on top of or coupled with those due to the bar's influence on the velocity field \citep{2000AJ....119..800D, Fragkoudi2019}.

In addition to their high amplitudes, the streaming motions in (\vrad{},\vphi,\vz) also exhibit complex patterns, some of which seem to coincide with the location of known spiral arms in the Galaxy \citep{GaiaCollKatz:2018,Kawata:2018,Eilers:2020,2022MNRAS.512.1574M,Khanna:2023,GaiaCollDrimmel:2023, Akhmetov:2024}. Indeed, test-particle simulations of spiral and bar perturbations predict such patterns both inside the spiral arms and in the inter-arm regions \citep{Faure:2014,monari2016}. Similar predictions have been made by $N$-body simulations and some cosmological simulations as well \citep[e.g.][]{Hunt2015,Grand:2016,Grand2026, Fragkoudi2019, Fragkoudi:2020}. The spiral structure of the Milky Way is complex, its contours, radial extent and pitch angles depend on the tracer population, and mapping it requires careful treatment of selection effects such as extinction \citep[e.g.][]{Drimmel_NIR_2000, Levine_2006, Reid:2019, Poggio:2021, Drimmel:2025, khanna2025, poggio26}. Given that non-axisymmetric structures leave distinct imprints on the velocity field -- from mean motions to higher-order signatures such as vertex deviation \citep{Roca-Fabrega:2014,khanna26,2026arXiv261206229F} -- mapping streaming motions offers a complementary probe of spiral structure in the Galaxy.

With \gdr4 we now have 66 months of data (nearly doubling the baseline since \gdr3), offering significant improvements in the astrometric precision (e.g., factors of $\sim$1.4 and $\sim$3 in parallax and proper motions respectively) \citep{Brown:2025,2026arXiv261206191G}. Furthermore reliable line-of-sight velocities are now available for nearly 90 million objects, trebling that of \gdr3 \citep{2026arXiv261205093S}. This offers an unprecedented view of the Galaxy, where for the first time we can build sizeable samples across a range of stellar ages and study their 6D phase-space. 

In this paper, we construct kinematic maps using \gdr4 for two stellar samples with distinct typical ages. In Section \ref{sec:data} we describe the selection of our datasets. We subsequently derive and compare the kinematic maps obtained with our two samples in Section \ref{sec:results}. Finally, in order to aid our interpretation, we compare our results with Milky Way analogues selected from the Auriga Superstars cosmological zoom simulations \citep{GGM17,Grand2024,Grand2026} in Section \ref{sec:comparison_Auriga}.

\section{Data}
\label{sec:data}

\begin{figure}[ht!]
\centering
\includegraphics[width=0.49\textwidth]{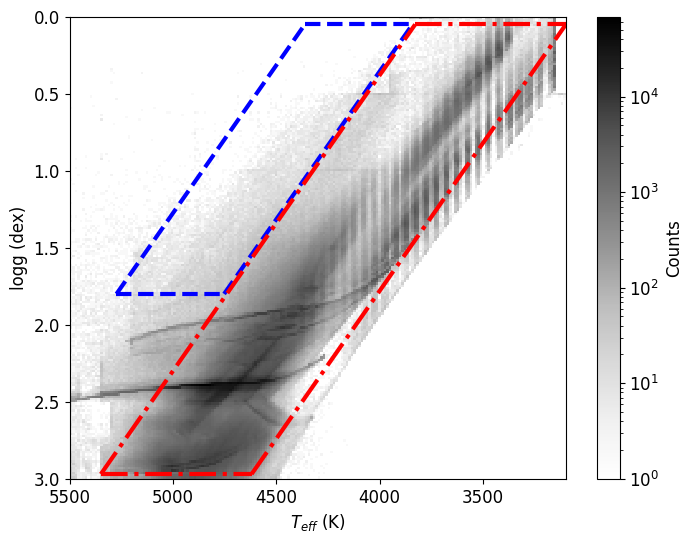}
\caption{Kiel diagram of the pre-selected sources (see more details in the text), shown by the greyscale 2D histogram. The dash-dotted red lines show the area selected for the old giant sample, while the blue dashed lines show the portion of the diagram covered by the young giant stars (after a metallicity cut is applied, see main text).
\label{fig:kiel_diagram}}
\end{figure}

\begin{figure}[ht!]
\centering
\includegraphics[width=0.49\textwidth]{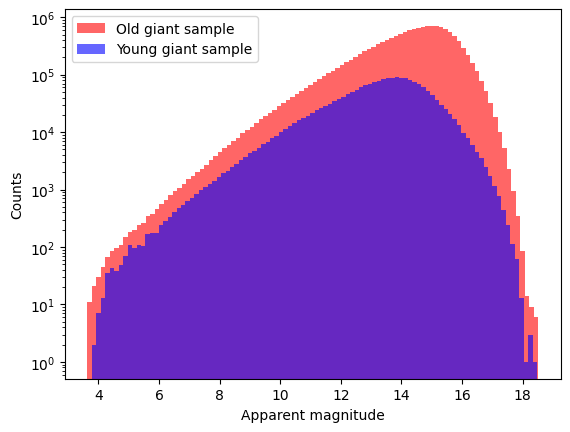}
\caption{Histogram of the apparent magnitudes G for our two selected samples.
\label{fig:Gmag_histogram}}
\end{figure}

This study relies on two distinct datasets designed to sample stars of different ages. One sample is constructed to consist of old Red Giant Branch (RGB) stars, while the other one targets young giant stars ($\lesssim$ 100-200 Myr). The two datasets are extracted from a common pre-selected sample of stars from the Gaia Data Release 4 catalog. Using astrophysical parameters from the GSP-phot module \citep{Andrae:2023_GSPphot}, we select stars with effective temperature \T\, between 3000 and 5500 K and surface gravity \g\, between 0 and 3 dex. Moreover, we select stars with $\texttt{parallax\_over\_error} > 5$, corresponding to a fractional parallax uncertainty of less than 20$\%$, and available line-of-sight measurements. We also remove globular cluster members from the catalog of \citet{Vasiliev:2021}, and both open cluster and globular cluster members from \citet{Hunt:2023}.The resulting pre-selected sample contains $14 \, 389 \, 224$ stars and is shown by the greyscale 2D histogram in Figure \ref{fig:kiel_diagram}. The specific selection of the two datasets is described in the following.

   \noindent \paragraph{Old giant sample.} The portion of the \T\ vs. \g\ space (also known as Kiel diagram) covered by the stars in Figure \ref{fig:kiel_diagram} is expected to cover a wide range of ages, as shown by the isochrones in Fig. B1 of \citet{Poggio:2022}. While old stars are expected to dominate in number, our goal here is to minimize potential contamination from young sources, to ensure that the kinematic maps constructed with this sample in Section \ref{sec:results} actually reflect the old and dynamically relaxed stellar populations of the Galactic disc. To this end, we select only sources that satisfy the following cuts in the Kiel diagram:
   \begin{equation}
   \label{eq:sample_selection}
   \begin{aligned}
   &0 <  \text{\g} /  \text{dex}  < 3 \\ 
   &\text{\g} > ( C \cdot \text{\T} + I_{L} ) \\ 
   &\text{\g} < ( C \cdot \text{\T} + I_{R} ) 
   \end{aligned}
   \end{equation}
   where the coefficient C=0.00192 $\rm{ dex \, K}^{-1}$ approximately follows the typical inclination of the Red Giant Branch \citep[see][]{DR3-DPACP-104}, while the intercepts $I_{L} = -7.3$ dex and $I_{R} = -5.9$ dex define respectively the left and right borders of the selected area, delimited by the red dash-dotted lines in Figure \ref{fig:kiel_diagram}. We end up with $14 \, 422 \, 149$ sources. The area of the Kiel diagram selected for this sample is expected to be mostly crossed by isochrones of stars older than 1 Gyr \citep[see Fig. B1 of ][]{Poggio:2022}. \break

   \noindent \paragraph{Young giant sample.} To complement the dataset selected above, we aim to identify sources with typical effective temperatures \T\, $\sim 4500 - 5000$ K and surface gravities \g\, of about $\sim$ 1 dex. This corresponds to the blue loop evolutionary stage \citep[see the massive sample in ][]{DR3-DPACP-104}, and, specifically, to its cold phases \cite[see Sample A in][]{Poggio:2022}. The selected area is shown by the dashed blue lines in Figure \ref{fig:kiel_diagram}, which correspond to a selection similar to the one shown in Equation \ref{eq:sample_selection}, but with stars having $0 <  \text{\g} /  \text{dex}  < 1.8$, and intercept parameters $I_{L} = -8.3$ dex and $I_{R} = -7.3$ dex. The portion of the Kiel diagram covered by this sample is expected to be crossed by isochrones of stars younger than 100 Myr \citep[see Fig. B1 of ][]{Poggio:2022}. However, a simple selection in \T\, and \g\, is not expected to lead to a perfectly pure sample of young giant stars, because the isochrones of a given age tend to move to the left (i.e. larger \T\ values) for lower values of metallicity in this area. We therefore apply a broad cut on $[M/H] > -1$ dex, to remove potential old metal-poor contaminants, ending up with $22 \, 121$ sources. To verify that the selected sample is indeed dominated by young stars, we performed two validation tests: (i) we plotted the distribution of the selected sources in the Galactic plane (not shown here), and verified that the spatial distribution shows evidence of spiral structure, as expected from young stellar populations; (ii) we computed the velocities in Galactocentric cylindric coordinates \citep[following the description reported in Section 3.2 of ][]{GaiaCollDrimmel:2023}, and verified that the azimuthal velocities are indeed consistent with a young stellar population, with a median value of $V_{\phi} = 228$ km/s. 
   \break

Figure \ref{fig:Gmag_histogram} illustrates the distribution of the apparent magnitude G of our old and young giant samples, shown respectively by the red and blue histograms. As we can see, the apparent magnitude distribution of the old giant stars increases down to approximately $G \sim 15$ mag, and then starts to decline for fainter magnitudes due to incompleteness. For the young giants, the decline starts at about $G \sim 14$ mag.
   
Although the main results of this paper rely on the pre-selection described above, we also explore an alternative query, based on the astrophysical parameters \texttt{teff}, \texttt{logg} and \texttt{mh} provided in the \texttt{gaia\_source} table. As explained in \citet{Creevey:2026}, those parameters have been taken from different Gaia modules, and an effort has been made to select the best astrophysical parameters for each source. In Appendix \ref{appendix_alternative_sample}, the analysis presented in this work is repeated using this alternative selection, to verify the robustness of our results.

For the two samples selected here, the kinematic maps presented in Section \ref{sec:results} are based on distances from the GSP-Phot module, to ensure consistency with the adopted selection procedure (based on GSP-Phot astrophysical parameters). Those distances estimates are available in the \texttt{distance\_gspphot} column of the \texttt{gaia\_source} table in Gaia DR4. However, to test the robustness of our maps, similar maps will be constructed for the samples based on the alternative selection criteria in Appendix \ref{appendix_alternative_sample} of this work, and computing individual distances as the inverse of the parallax, after applying the parallax bias correction recommended by \citet{Lindegren:2026} (available in the \texttt{tentative\_parallax\_correction} column from the \texttt{gaia\_source} table). Reconstructing the maps using alternative sample selections and varying distance-estimation serves as a validation test to ensure that the results presented in Section \ref{sec:results} are not sensitive to the specific choice of parameters or distance estimates.


\section{Results}
\label{sec:results}

\begin{figure*}[ht!]
\centering
\includegraphics[width=0.49\textwidth]{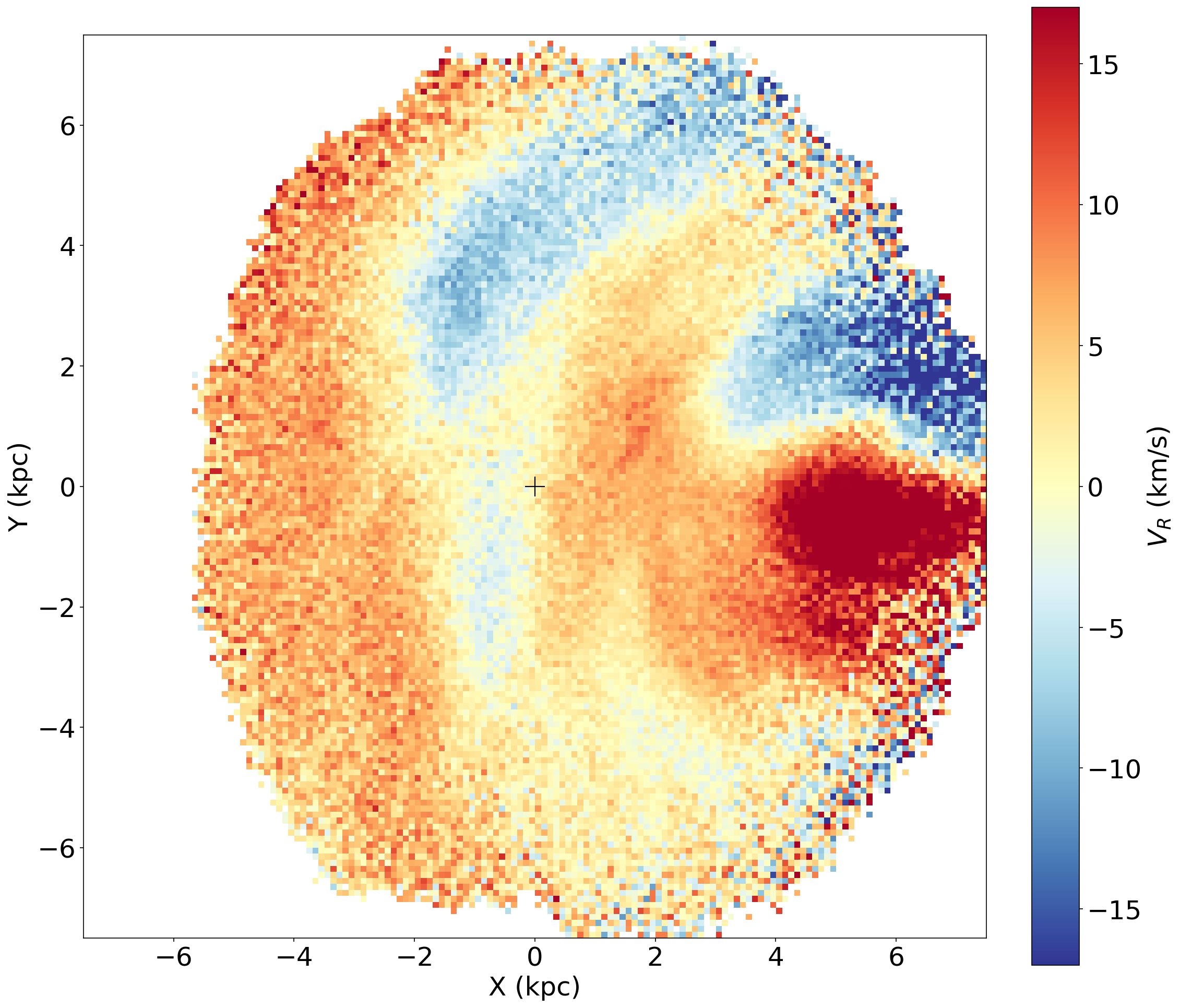}
\includegraphics[width=0.49\textwidth]{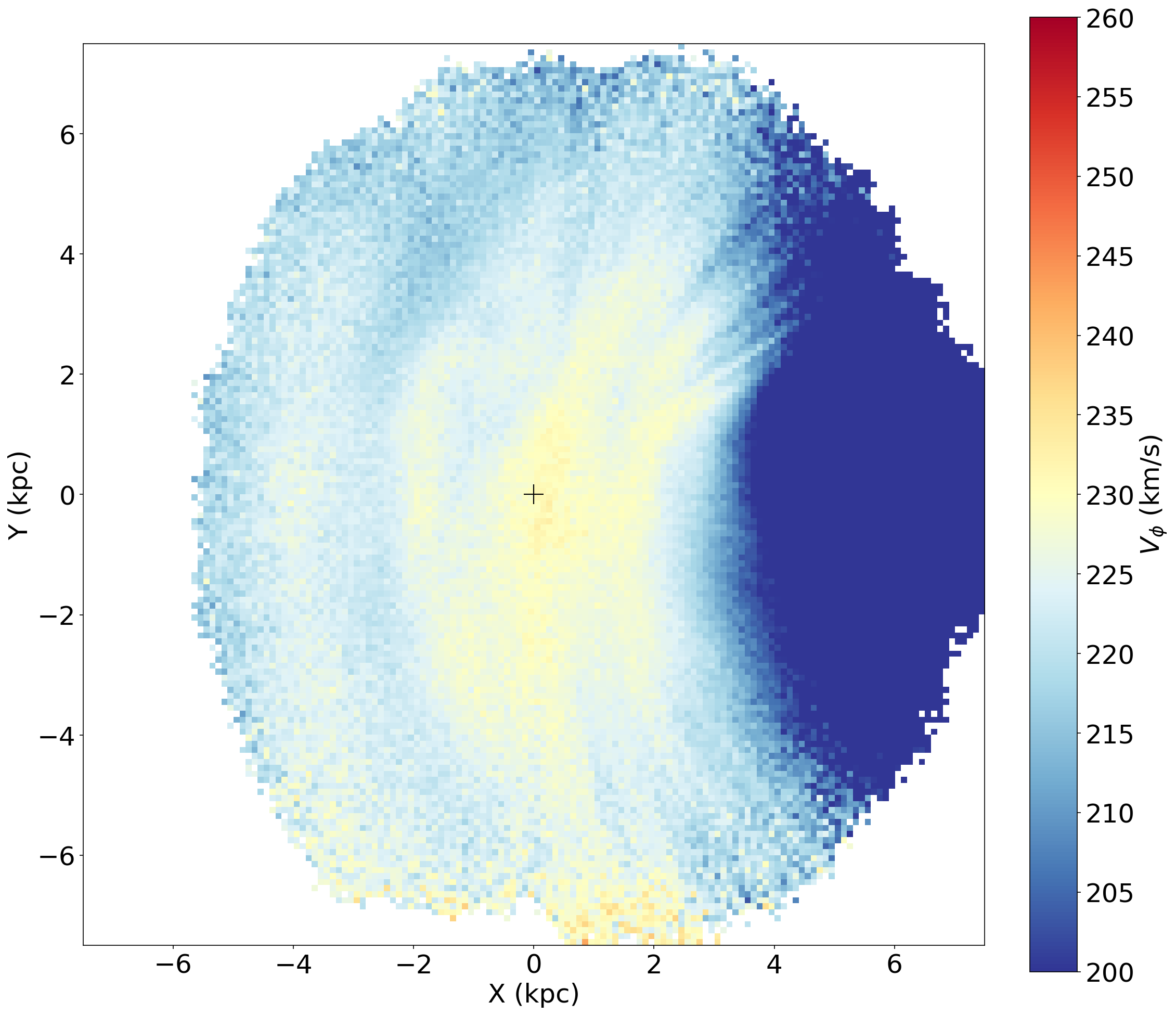}
\caption{ \emph{Left panel}: Median radial velocities $V_R$ for the old giant sample. The Sun's position is shown by the black cross in (0,0). The Galactic center is to the right, in (X, Y) = ($R_{\odot}$, 0). Galactic rotation is going clockwise. \emph{Right panel}: Same as the left panel, but showing the median azimuthal velocity $V_{\phi}$.
\label{fig:kinematic_maps_old_giants}}
\end{figure*}

\begin{figure*}[ht!]
\centering
\includegraphics[width=0.49\textwidth]{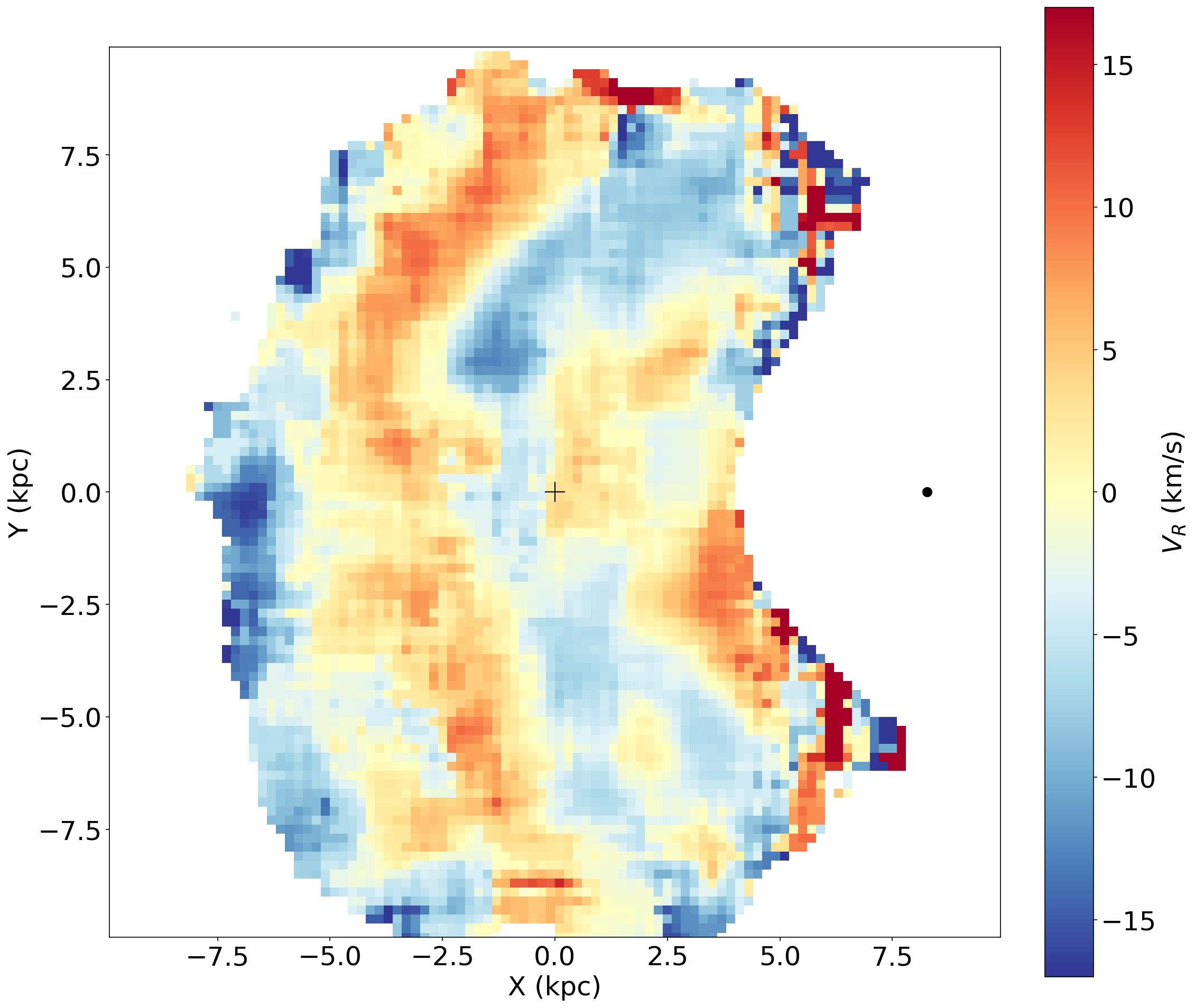}
\includegraphics[width=0.49\textwidth]{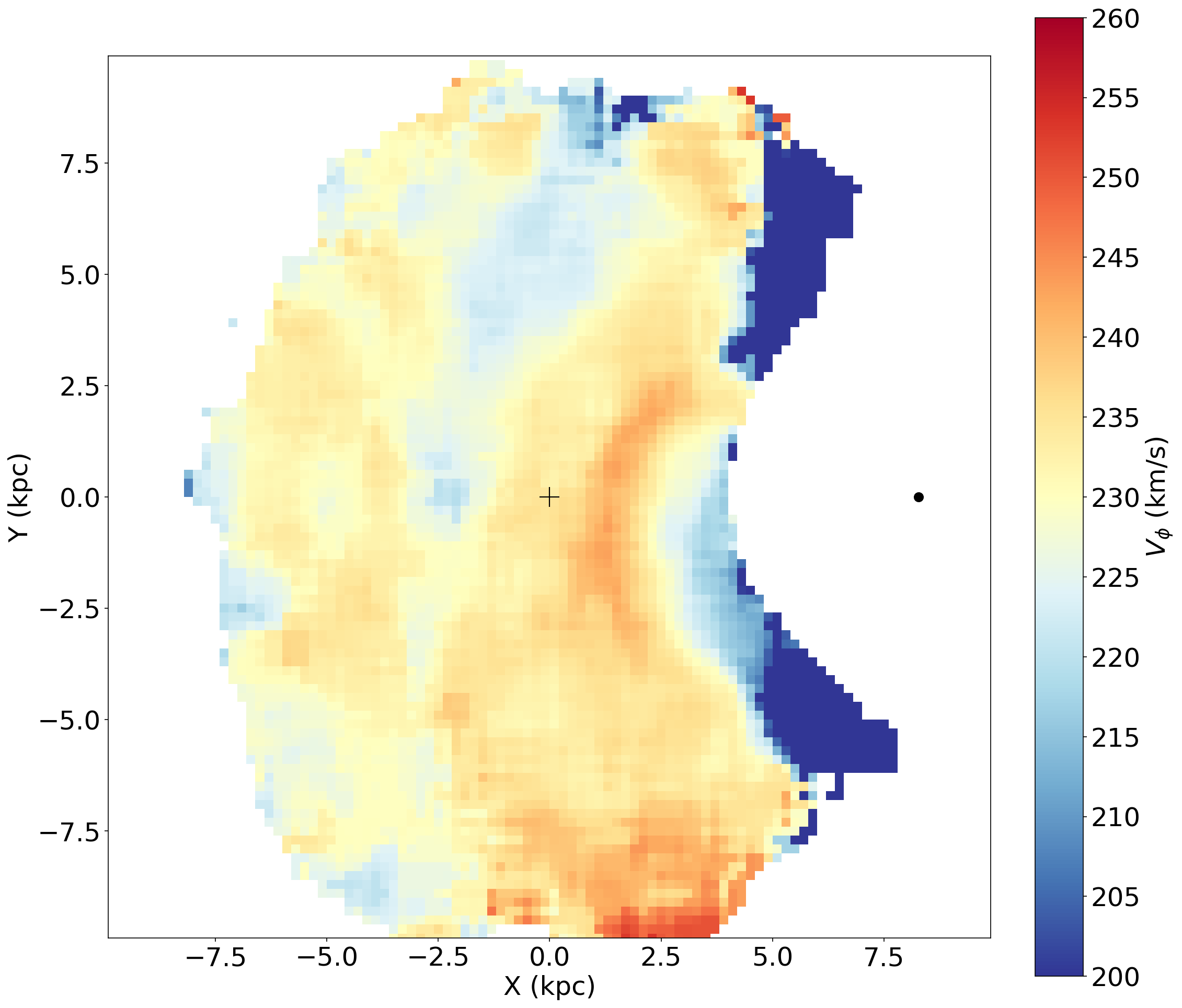}
\caption{ \emph{Left panel}: Median radial velocities $V_R$ for the young giant sample. Stars in the inner Galaxy ($R<5$ kpc) have been removed from the map. \emph{Right panel}: Median azimuthal velocities $V_{\phi}$ for the young giant sample.
\label{fig:kinematic_maps_young_giants}}
\end{figure*}

\begin{figure*}[ht!]
\centering
\includegraphics[width=0.49\textwidth]{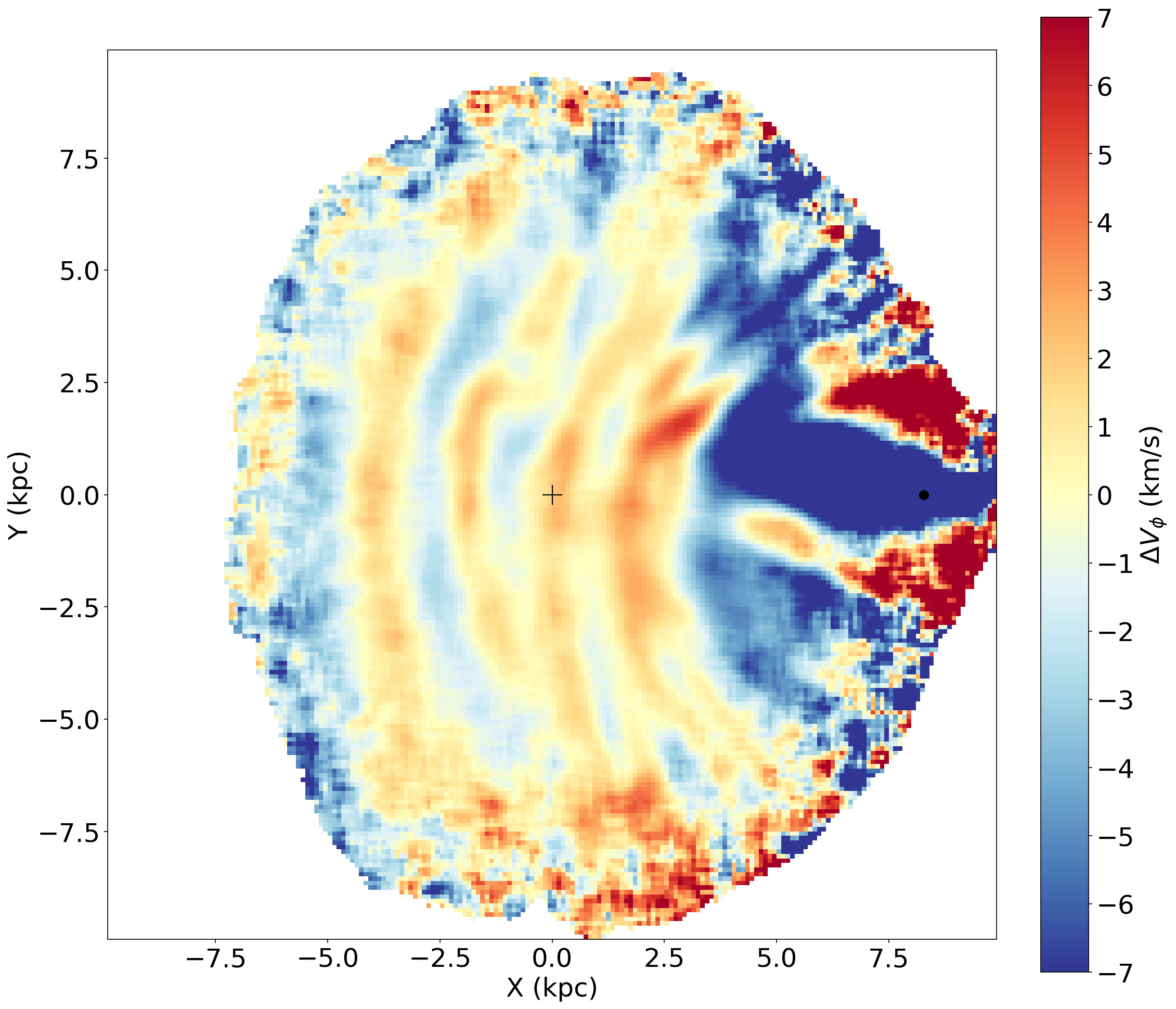}
\includegraphics[width=0.49\textwidth]{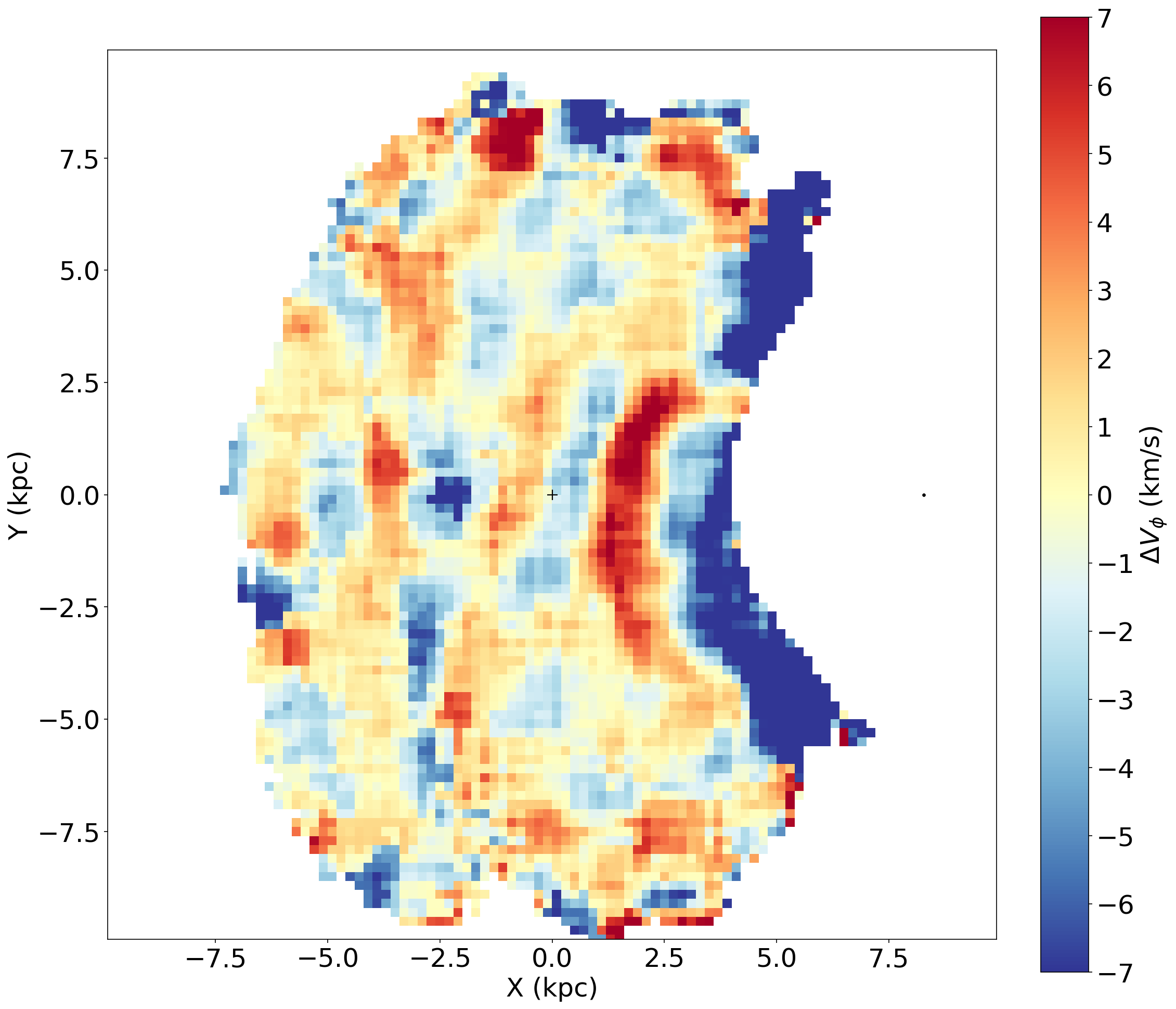}
\caption{ Map of residual azimuthal velocities $\Delta V_{\phi}$ for the old (left panel) and young (right panel) giant sample (see details in the text).
\label{fig:deltaVphi_old_and_young_giants}}
\end{figure*}

\begin{figure}[ht!]
\centering
\includegraphics[width=0.49\textwidth]{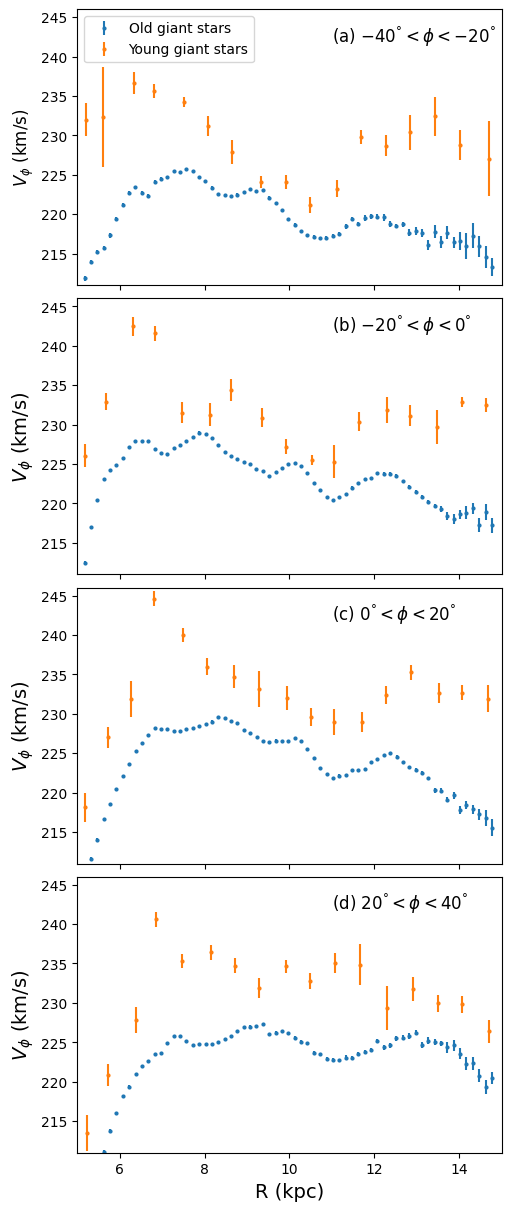}
\caption{ Median azimuthal velocity $V_{\phi}$ as a function of Galactocentric radius R for the old (blue dots) and young (orange dots) giant sample for different slices in Galactic azimuth $\phi$, as indicated in each panel. The median $V_{\phi}$ is calculated over non-overlapping bins in R of 0.15 kpc and 0.6 kpc width, respectively, for the old and young giant sample. Vertical error bars show the bootstrap error on the median. 
\label{fig:azimuthal_slices_Vphi_vs_R}}
\end{figure}

\begin{figure}[ht!]
\centering
\includegraphics[width=0.49\textwidth]{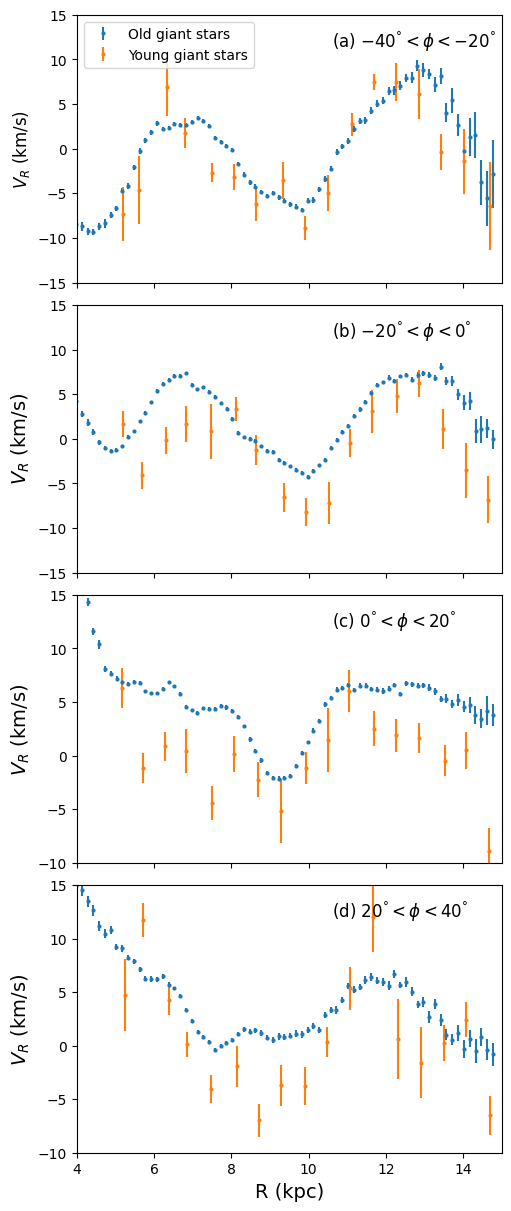}
\caption{ Same as Figure \ref{fig:azimuthal_slices_Vphi_vs_R}, but now showing the median radial velocity $V_{R}$ as a function of Galactocentric radius R for different slices in Galactic azimuth $\phi$.
\label{fig:azimuthal_slices_VR_vs_R}}
\end{figure}

As anticipated in the previous Section, for each source in our two samples we determine the individual three-dimensional velocities in Galactocentric cylindric coordinates. We assume a distance of the Sun from the Galactic center $R_{\odot}=8.277$ kpc \citep{Gravity:2022}, and the values of the solar velocity reported in \citep{GaiaCollDrimmel:2023}. The left panel of Figure \ref{fig:kinematic_maps_old_giants} shows the median radial velocity $V_R$ 
for the old giant sample. Red and blue regions indicate outward and inward motions with respect to the Galactic center, respectively. The map is constructed using a grid of non-overlapping pixels of 0.1 kpc x 0.1 kpc size along the X and Y coordinates. Only pixels with more that 50 stars are shown. 

The inner regions of the $V_R$ map exhibit a prominent bisymmetric feature, which is a part of the expected quadrupole pattern characteristic of kinematics supporting a bar. Such a pattern has been observed by \citet{Bovy:2019, Queiroz:2021, GaiaCollDrimmel:2023} and others. In the outer regions, we identify an alternating pattern of positive and negative $V_R$ velocities, consistent with the maps previously obtained by \citet{GaiaCollDrimmel:2023} with their RGB sample. With the new data, however, we can perhaps discern slightly more structure. For instance, the vertical red ($V_R>0$) feature between the Sun and the bar quadrupole likely consists of two distinct features, which appear clearly separated in the lower part of the plot (IV Galactic quadrant). Although this behaviour was already hinted at in the DR3 data, the new dataset allows us to resolve the curvature of the features more clearly.

However, the most notable improvement in the in-plane kinematics of our dataset is seen in the azimuthal velocity maps, as explained in the following. The right panel of Figure~\ref{fig:kinematic_maps_old_giants} shows the median azimuthal velocity $V_{\phi}$ of our old giant sample, using the same binning scheme adopted for the $V_R$ map. The adopted color range is tailored to highlight features in the outer disc ($R>5$ kpc). The inner regions of the Galaxy are beyond the scope of this paper and, as expected, exhibit azimuthal velocities lower than $\sim 200$ km/s, therefore appearing saturated in the figure. In the outer disc, it is interesting to note that the median $V_{\phi}$ does not vary monotonically with Galactocentric radius; rather, it exhibits systematic undulations with amplitudes of $\sim 5$ km/s, which appear as arch-like features in the (X,Y) plane. Specifically, we identify four major arch-like features with enhanced $V_{\phi}$, which are located at approximately $X \sim 2, 0, -2$ and -4 kpc along the X-axis (at the Sun's azimuth, $Y=0$). These features are separated from one another by regions of relatively lower azimuthal velocity, creating an alternating pattern in $V_{\phi}$. That such an old sample shows such relatively narrow features is somewhat surprising, and this will be discussed later in the text.

We now focus on the kinematic maps obtained with the young giant sample. Figure \ref{fig:kinematic_maps_young_giants} shows the median $V_R$ (left panel) and median $V_{\phi}$, using overlapping bins spaced by 0.2 kpc along the X and Y coordinates, with a binsize of 1.3 kpc. For this sample, constructing non-overlapping pixels as small as 0.2 kpc was not feasible due to the lower number statistics. In the outer disc, the $V_R$ map exhibits a clear alternating pattern, which has been already seen with a similar stellar population in our previous paper \citep{Poggio:2025}, but here is mapped over a larger area. We also note that this map covers a larger area of the outer disc compared to the old giant sample.
The map of the azimuthal velocity $V_{\phi}$ map obtained from the young giant sample (right panel of Figure \ref{fig:kinematic_maps_young_giants}) exhibits distinct substructures, producing a non-monotonic variation with Galactocentric radius. Also, the variation of the azimuthal velocity covers a large range than those seen in the old stars.

To better highlight the features detected in the $V_{\phi}$ maps of our two samples, we now produce a residual velocity map. For the old giant sample, we construct a regular grid with 0.1 kpc spacing in the (X,Y) plane and, at each pixel location, subtract the median $V_{\phi}$ computed over a 2.5 kpc $\times$ 2.5 kpc area from the one computed over a local 0.5 kpc $\times$ 0.5 kpc box. This method is designed to highlight local features relative to large-scale variations in the Galactic disc. It is analogous (though not identical) to common approaches that subtract the Galaxy's rotation curve determined over a limited range in azimuth \citep[e.g.][]{GaiaCollDrimmel:2023,khanna26}. Figure \ref{fig:deltaVphi_old_and_young_giants} (left panel) shows the resulting residual map of $\Delta V_{\phi}$ for the old giant sample, in which the features identified in the $V_{\phi}$ map stand out more prominently, clearly showing four extended but coherent features with somewhat different orientations. We will compare these features to the known spiral structure further below. 

To test the robustness of the observed features in the old giants $\Delta V_{\phi}$ map against different methods, we subtracted the median azimuthal velocity of the disc $\overline{V_{\phi}}(R)$, computed over Galactic azimuthal\footnote{In this work, we define the Galactic azimuth $\phi$ as increasing in the direction of Galactic rotation, and equal to 0$^\circ$ toward the Galactic anticenter} angles $|\phi| < 30^{\degree}$, from the median $V_{\phi}$ at each pixel location in the Galactic disc, similar to common approaches. As expected, all four identified arch-like features are recovered with this method as well. However, we note note that, compared to our method, subtracting the $V_{\phi}(R)$ profile is more prone to distance errors at large distances, because it assumes the same profile as the baseline everywhere in the disc. On the contrary, our approach is more dynamic, and accounts for systematic variations in the background baseline across the disc.

The right panel of Figure \ref{fig:deltaVphi_old_and_young_giants} shows the residual velocity map $\Delta V_{\phi}$ for the young giant sample. Due to 
smaller sample size (compared to the old giant sample), the adopted grid spacing is 0.2 kpc, and the $\Delta V_{\phi}$ is computed for each position as the difference between the median $V_{\phi}$ in a 1.3 $\times$ 1.3 kpc box and the median $V_{\phi}$ over a 2.5 $\times$ 2.5 kpc area. For this sample, we plot cells with at least 7 stars. Due to the low-number statistics, features in the $\Delta V_{\phi}$ map appear noisier and less defined in the young giant sample compared to the old giant sample. Nevertheless, we are able to discern two arch-like features oriented almost vertically at approximately $X \sim$ 2 and -4 kpc, similar to the old giant stars, with an additional diagonal feature located at slightly larger radii compared to the Sun, crossing approximately $X \sim$ -1 kpc at the Sun's azimuth. While the presence of the observed $\Delta V_{\phi}$ features is expected to be real, we caution that the limited number of stars in this sample may cause local statistical fluctuations, and therefore interpret the exact details of $\Delta V_{\phi}$ features with caution.

Figure \ref{fig:azimuthal_slices_Vphi_vs_R} shows the median azimuthal velocity $V_{\phi}$ as a function of R for our old and young giant sample, using sectors spanning $20^\circ$ in Galactic azimuth. We adopted non-overlapping bins in R 0.15 kpc and 0.6 kpc width, respectively, for the old and young giant sample. For each bin, the bootstrap error on the median $V_{\phi}$ is shown by the vertical error bar. As expected from the well known velocity dispersions of the Galaxy, the standard deviation of $V_{\phi}$ has typically values of the order of $\sim$ 50 km/s, much larger than the bootstrap error on the median shown in Fig. \ref{fig:azimuthal_slices_Vphi_vs_R}. As we can see, $V_{\phi}$ exhibits characteristic undulations with an amplitude of roughly $\sim 5$ km/s and a radial wavelength of $\sim$ 2 kpc. 

Figure \ref{fig:azimuthal_slices_VR_vs_R} shows the same as Figure \ref{fig:azimuthal_slices_Vphi_vs_R}, but now with the median $V_R$. As we can see, typical variations in $V_R$  exhibit amplitudes on the order of tens of km/s or greater, in agreement with previous observations \citep[][]{GaiaCollDrimmel:2023, Friske:2019}. Given that several studies in the literature examine the variation of $V_R$ as a function of angular momentum $L_Z$ \citep[e.g.][]{Friske:2019,Cao:2024}, we also present a version of Figure \ref{fig:azimuthal_slices_VR_vs_R} plotted against $L_Z$ rather than R (see Figure \ref{fig:azimuthal_slices_VR_vs_Lz} in Appendix \ref{appendix_VR_vs_Lz}). As already observed in the 2D kinematic maps shown above, Figure \ref{fig:azimuthal_slices_Vphi_vs_R}, \ref{fig:azimuthal_slices_VR_vs_R}, and \ref{appendix_VR_vs_Lz} show clear azimuthal dependencies of both $V_{\phi}$ and $V_{R}$.

\subsection{Comparison with spiral arms}
\label{sec:comparison_spiral_arms}

\begin{figure*}[ht!]
\centering
\includegraphics[width=0.4\textwidth]{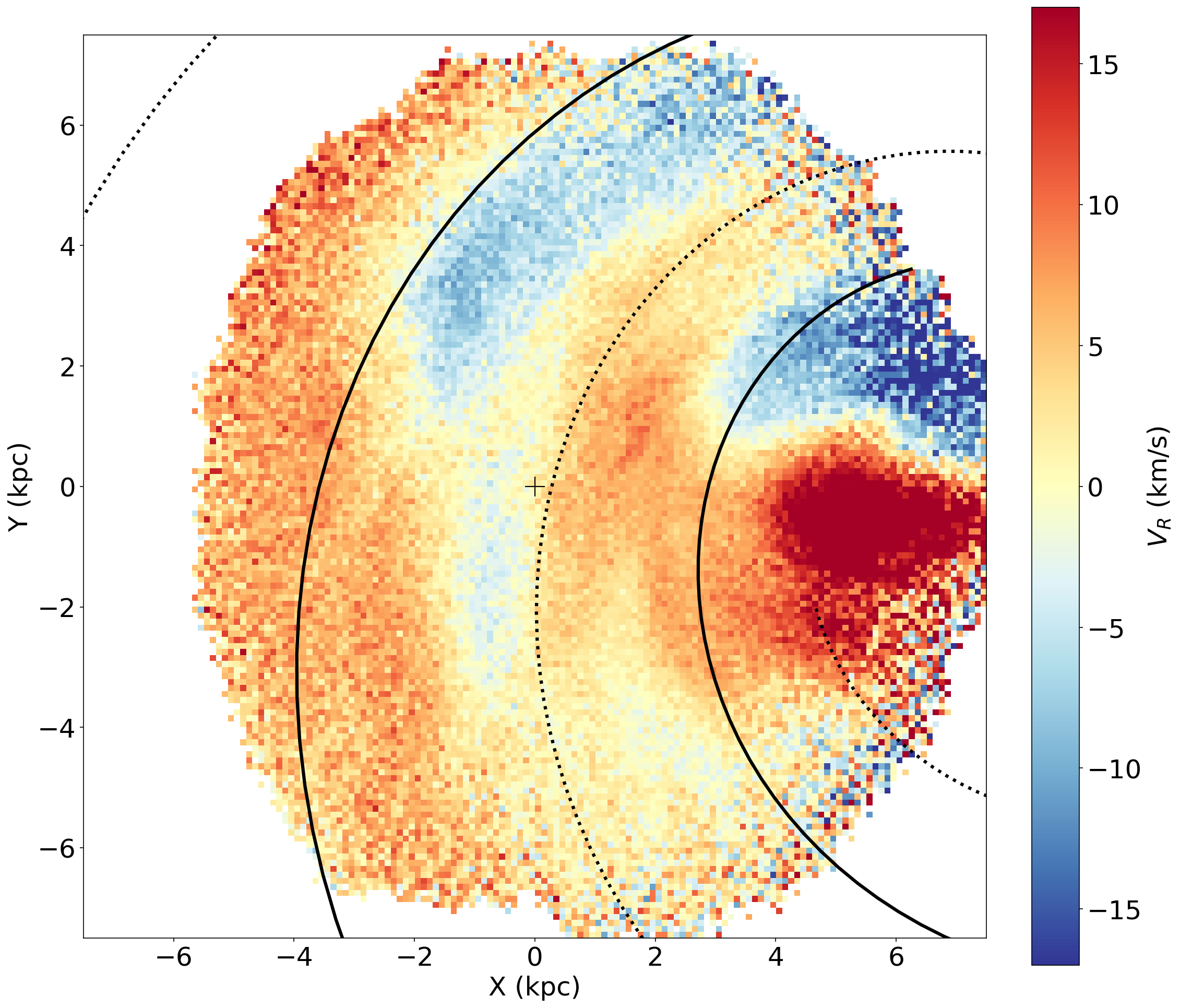}
\includegraphics[width=0.4\textwidth]{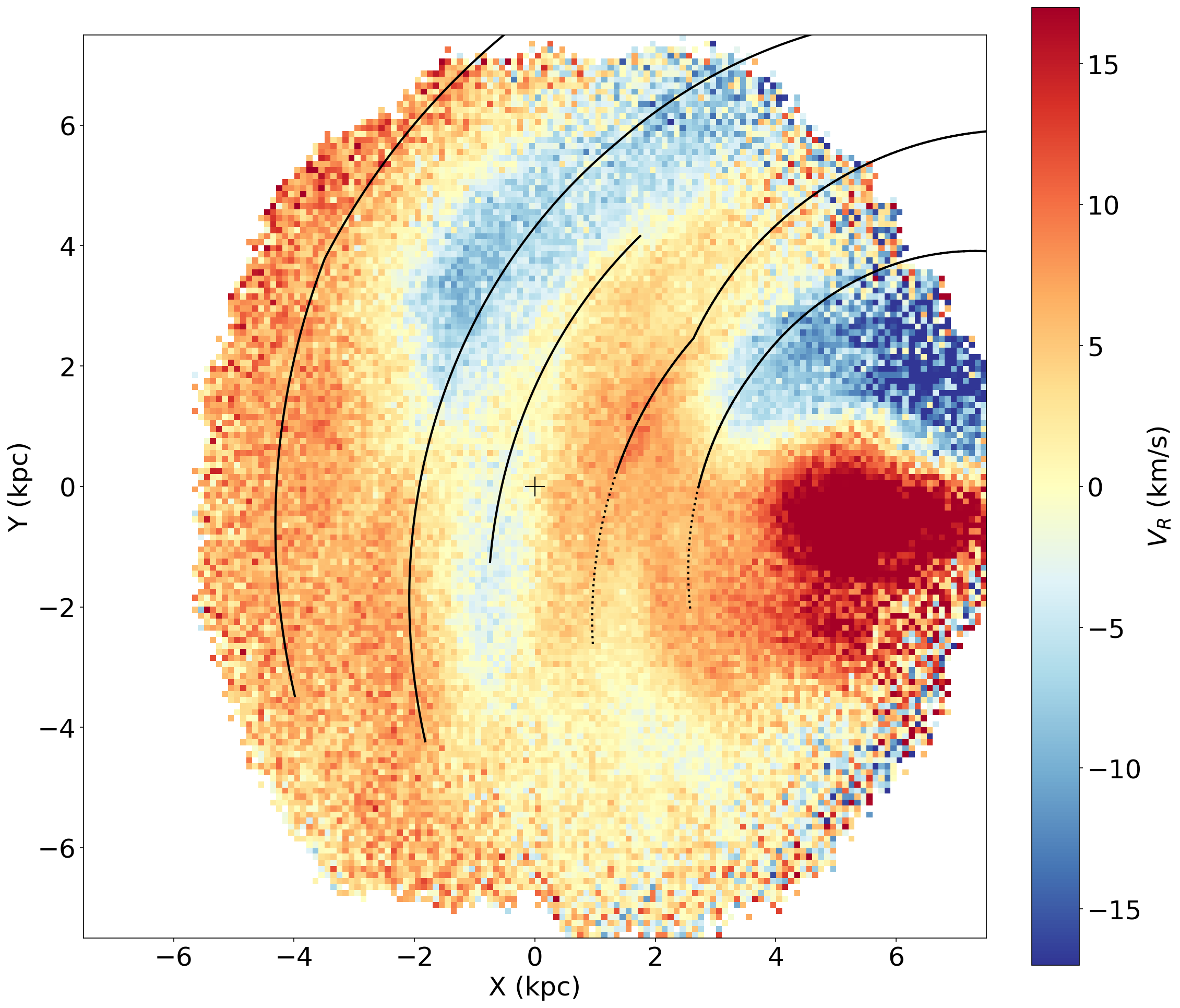}
\includegraphics[width=0.4\textwidth]{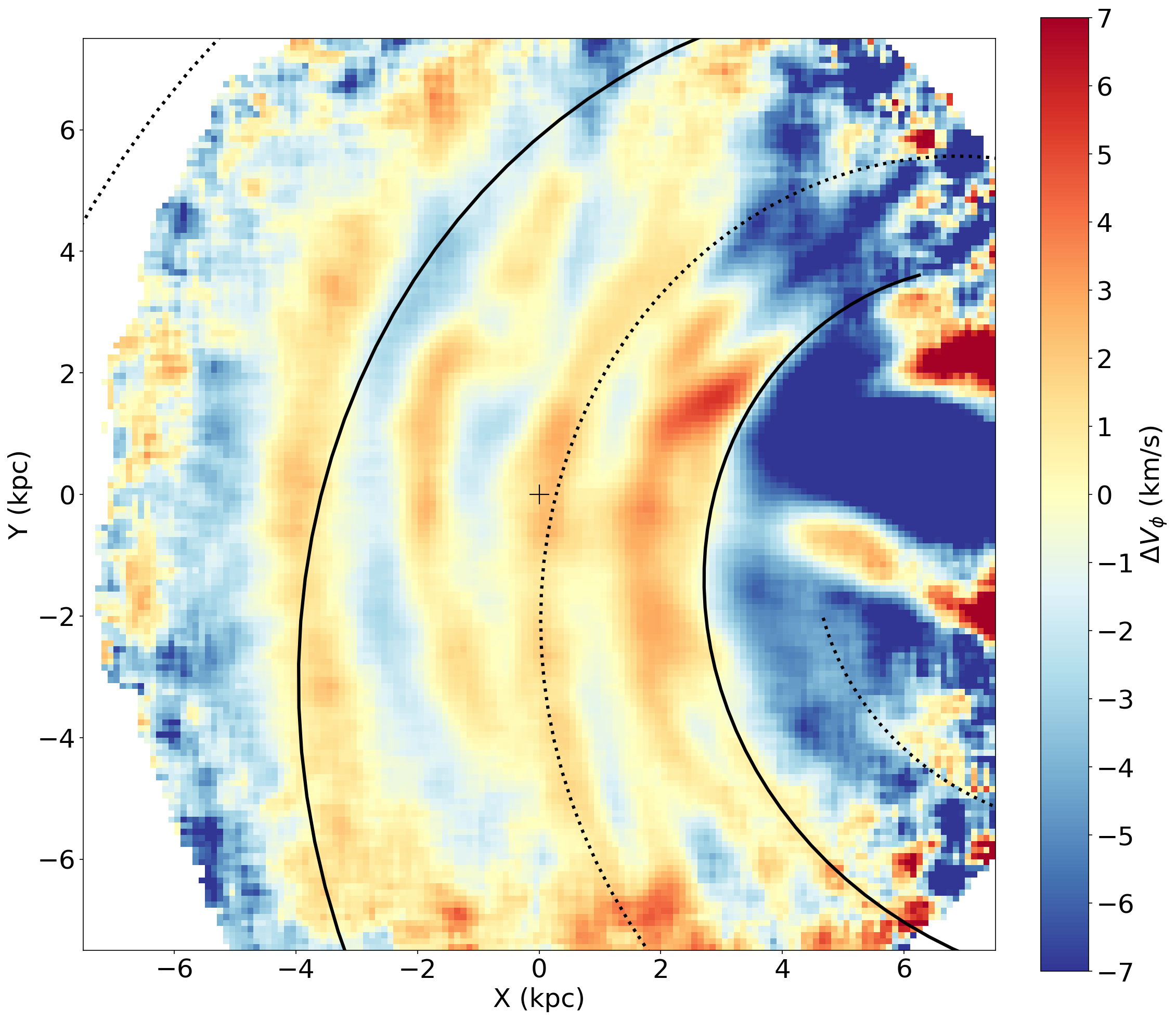}
\includegraphics[width=0.4\textwidth]{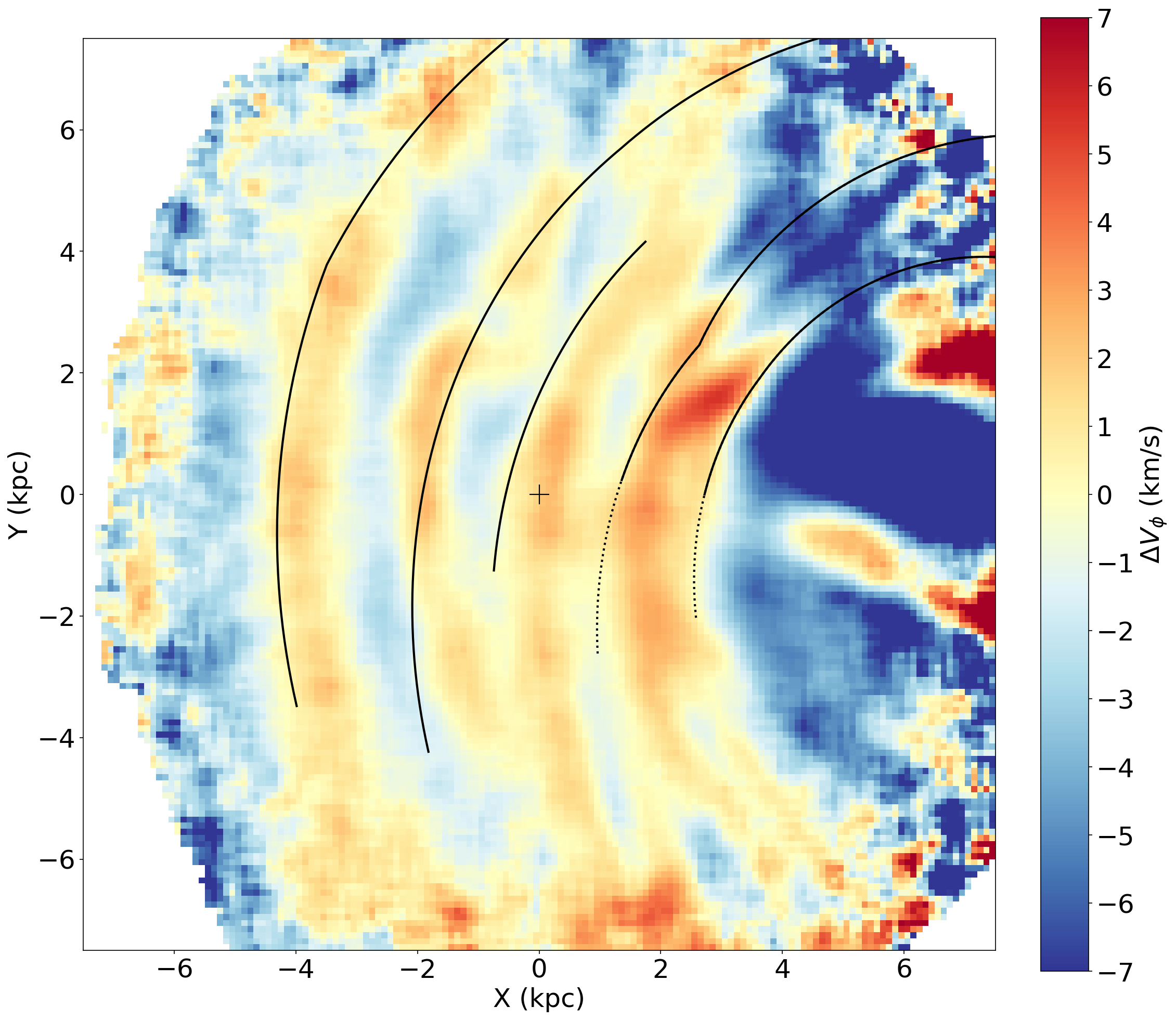}
\caption{ Comparison between the $V_R$ map (upper row) and $\Delta V_{\phi}$ map (bottom row) based on the old giant sample and the spiral arms model from \citet{Drimmel_NIR_2000} (left column) and from \citet{Reid:2019} (right column). For the \citet{Drimmel_NIR_2000} model (left column), the two-arm spiral model is shown by the solid lines, whereas the dotted lines show the minimum interarm-density. For the \citet{Reid:2019} model (right column), the spiral arms are shown as solid lines, and their proposed extrapolation as dotted lines. The following arms are shown, respectively from left to right: the Outer arm, the Perseus arm, the Local arm, the Sagittarius-Carina arm, and the Scutum arm.
\label{fig:comparison_VRDeltaVphimaps_old_giants_spiral_arms}}
\end{figure*}

To place our observational results into a broader dynamical context, it is instructive to compare the kinematic maps derived in the previous section with models of the spiral structure in the Milky Way, in order to assess whether there is any correspondence between them. It should be noted, however, that there is no consensus on the geometry of the spiral structure in the Milky Way, and that the properties of the spiral arms (i.e. number of arms, pitch angle, width, etc.) can depend strongly on the age of the adopted stellar tracers. In the following, we compare our kinematic maps against different spiral arm models available in the literature, selected according to the characteristic age of each stellar population.

Figure \ref{fig:comparison_VRDeltaVphimaps_old_giants_spiral_arms} shows the comparison between the spatial arm locii in the Near Infra-Red (NIR), based on the two-arm model from \citet{Drimmel_NIR_2000}, and the $V_R$ map (upper left panel) and the $\Delta V_{\phi}$ map (bottom right panel) of our old giant sample. This model is based on the 240 $\mu m$ and K band emission profiles of the Galactic plane, and describes the non-axisymmetric density variation in the old stellar population. Therefore, it represents a suitable reference model against which to compare the kinematics of our old giant stars sample. The arm geometry is shown by the two solid lines, while the $\pi/2$ phase-shifted dotted curves correspond to the minimum inter-arm density. The large-scale streaming motions in $V_R$ hint at a possible association, especially along the inter-arm dashed curve, as already observed with Gaia DR3 data \citep{GaiaCollDrimmel:2023}. 

However, the improvement in the kinematic measurements from Gaia DR4 allows us to detect clear non-axisymmetric features in $\Delta V_{\phi}$, which were not visible in Gaia DR3 maps \citep{GaiaCollDrimmel:2023}. The lower left panel of Figure \ref{fig:comparison_VRDeltaVphimaps_old_giants_spiral_arms} shows a clear correspondence between an arch-like positive $\Delta V_{\phi}$ feature and the inter-arm dotted curve from the NIR model that passes close to the Sun's position. On the other hand, the association between the other $\Delta V_{\phi}$ features and the spiral arm geometry from \citet{Drimmel_NIR_2000} is less clear.

The right column of Figure \ref{fig:comparison_VRDeltaVphimaps_old_giants_spiral_arms} shows the comparison between our old giants kinematic maps and the model from \citet{Reid:2019}. It should be noted that this model is based on masers observations, which are expected to trace zero-age objects. The comparison between \citet{Reid:2019} model, based on very young tracers, and the old stellar populations adopted here might therefore require careful handling. Nevertheless, we see some corresponce between the observed features and the kinematic maps. While this is somewhow unexpected, here we provide three possible (non mutually-exclusive) explanations. First, in the approach adopted by \citet{Reid:2019}, the assignment of the individual sources to each specific spiral arm is not only based on the spatial geometry of the sources, but also on their kinematics. (In contrast, all other spiral arm models considered here are derived purely from their three-dimensional spatial distribution.) It is therefore possible that the maser kinematics somehow influenced the final result on the spiral arm geometry, which, in turns, shows some agreement with the kinematics maps of the older stellar populations. A second possibility is that our sample of old giant stars contains some young star contaminants, which influence the final resulting map. It should be noted, however, that old stars are expected to strongly dominate the stellar number density along the RGB, and even more so within the region defined by the selection cuts in Section \ref{sec:data}. Consequently, the fraction of young stars in our old giant sample should be very small, if not negligible. Finally, it is possible that the structure of the young Galactic disc populations and the kinematics of the old stellar populations are dynamically linked, through a mechanism that is not yet fully understood.

\begin{figure*}[ht!]
\centering
\includegraphics[width=0.33\textwidth]{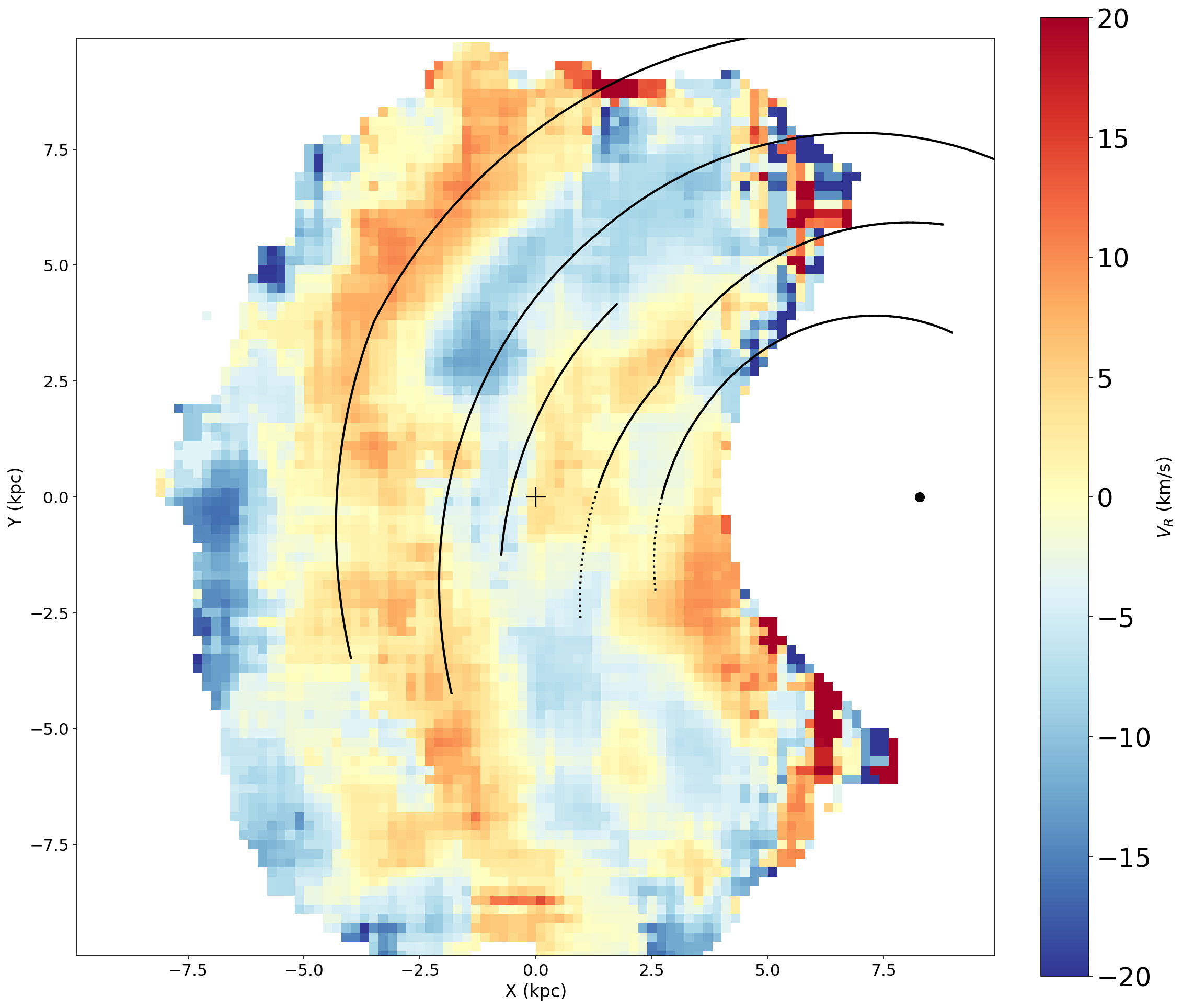}
\includegraphics[width=0.33\textwidth]{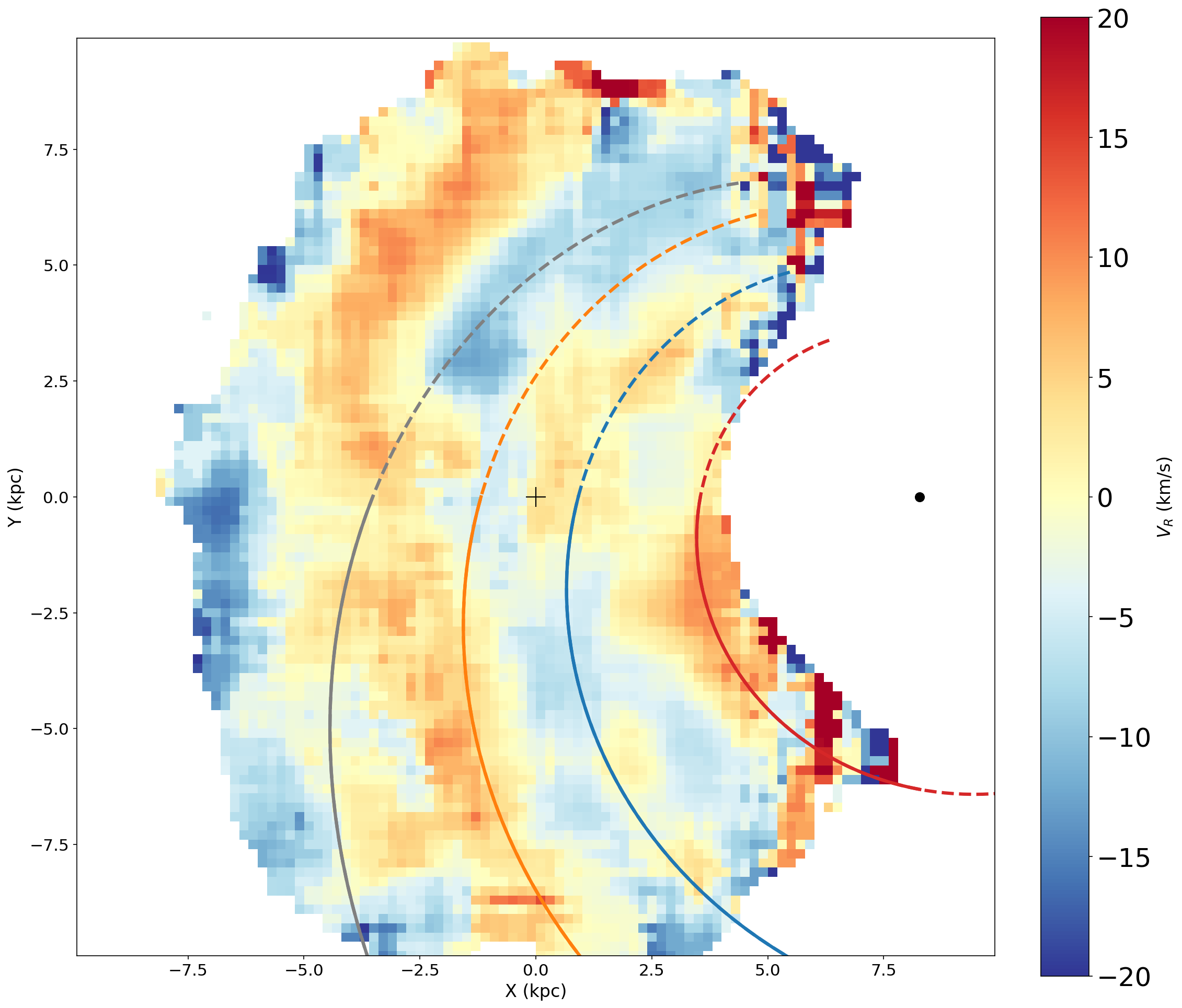}
\includegraphics[width=0.33\textwidth]{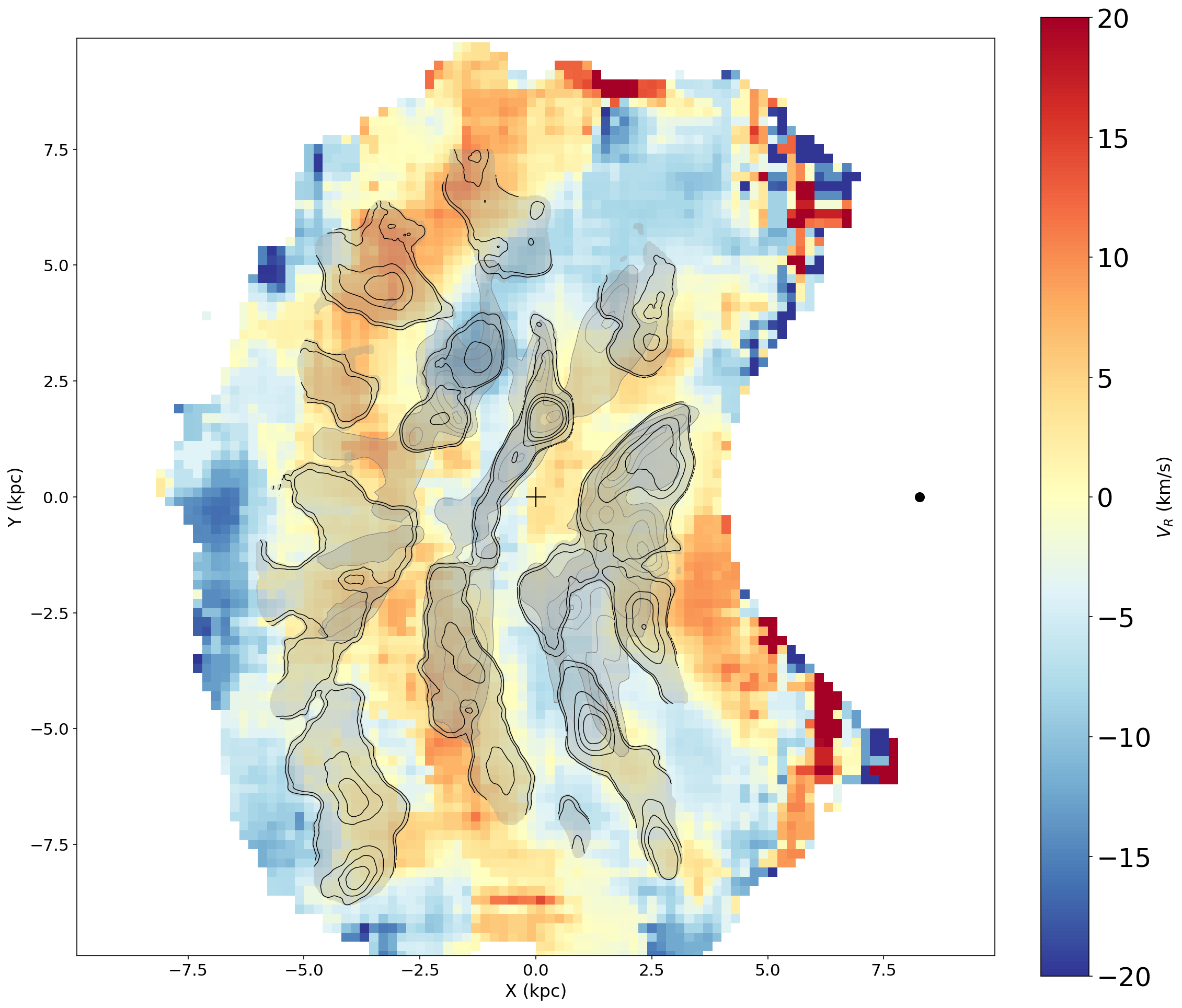}
\includegraphics[width=0.33\textwidth]{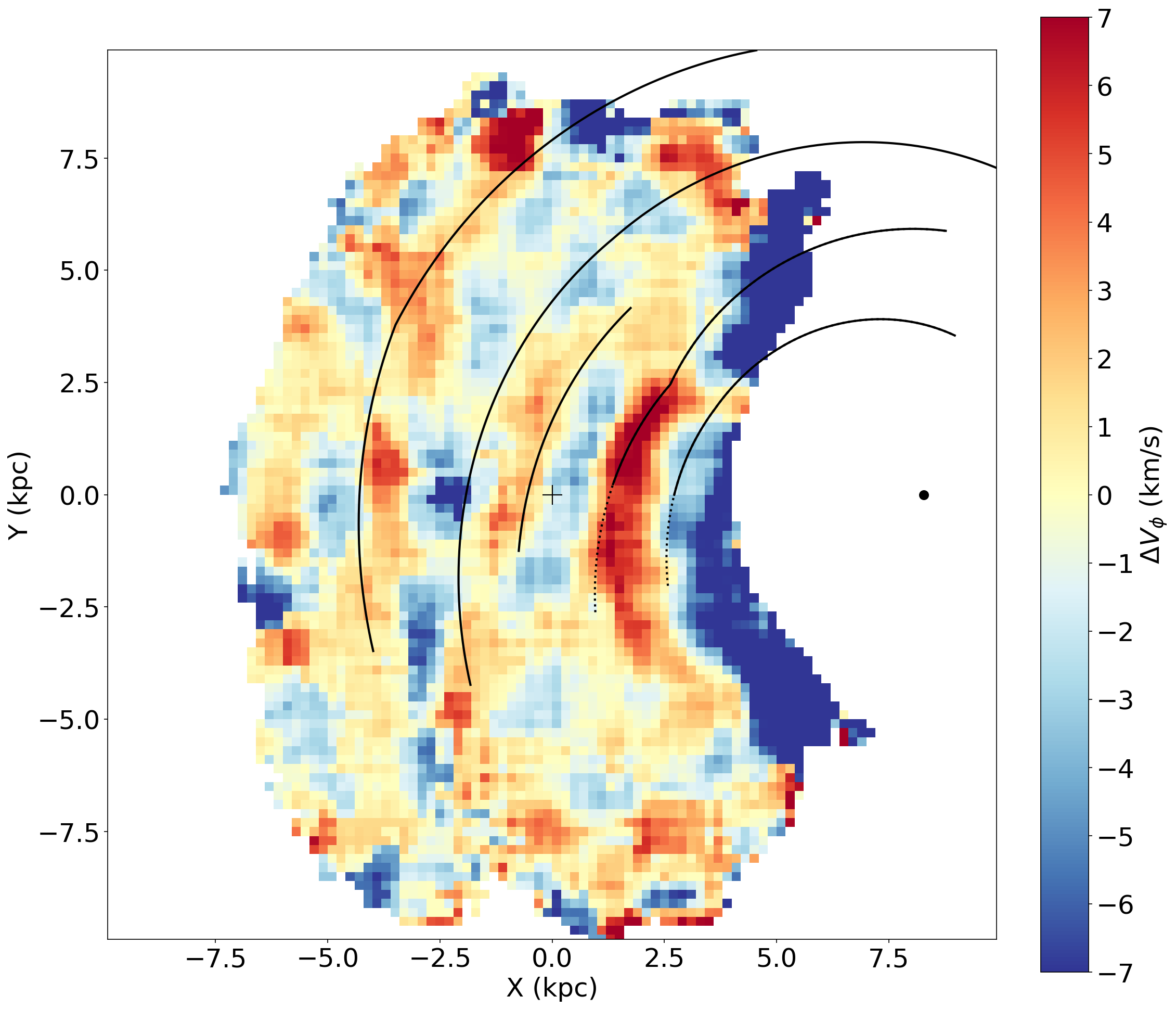}
\includegraphics[width=0.33\textwidth]{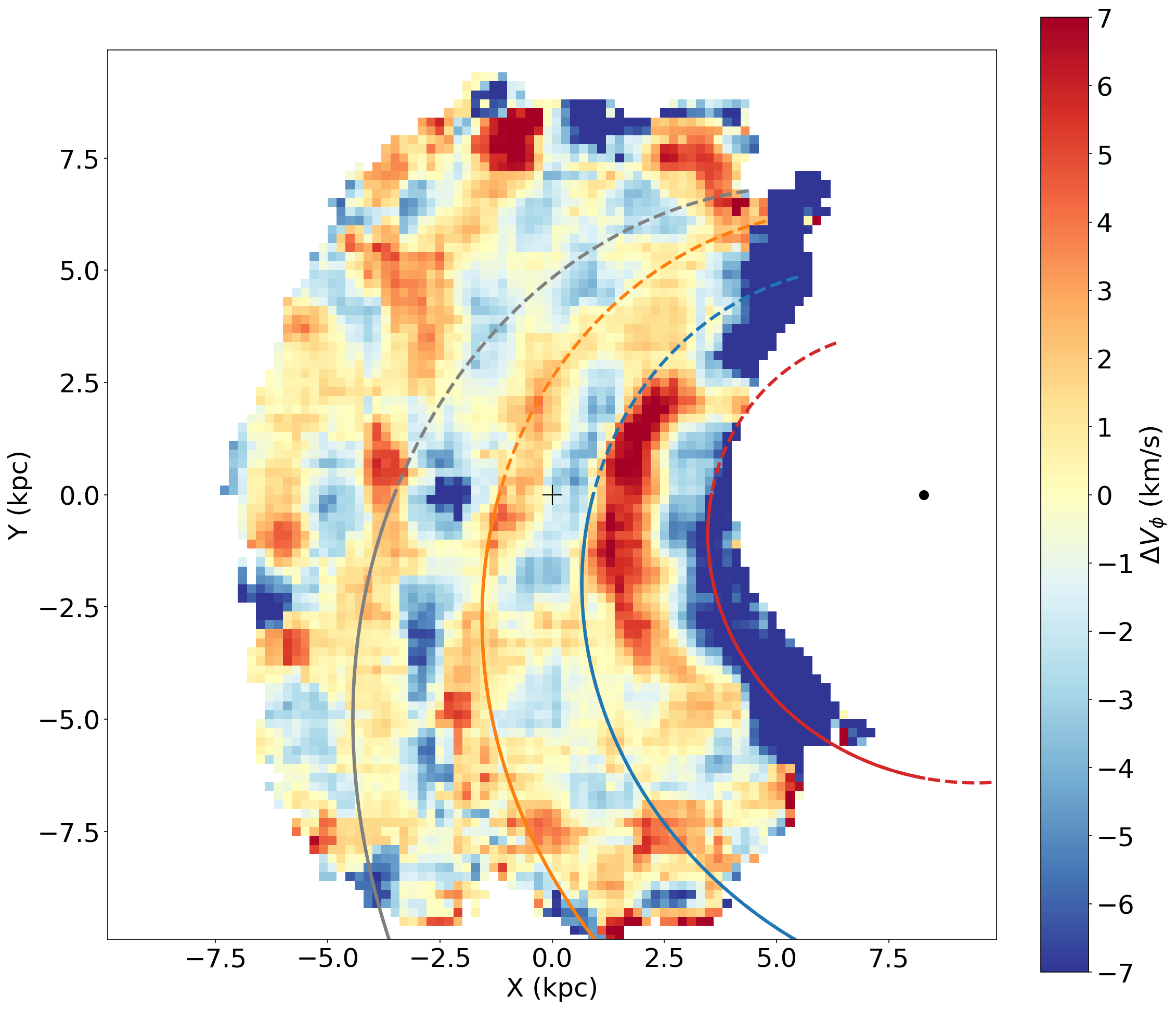}
\includegraphics[width=0.33\textwidth]{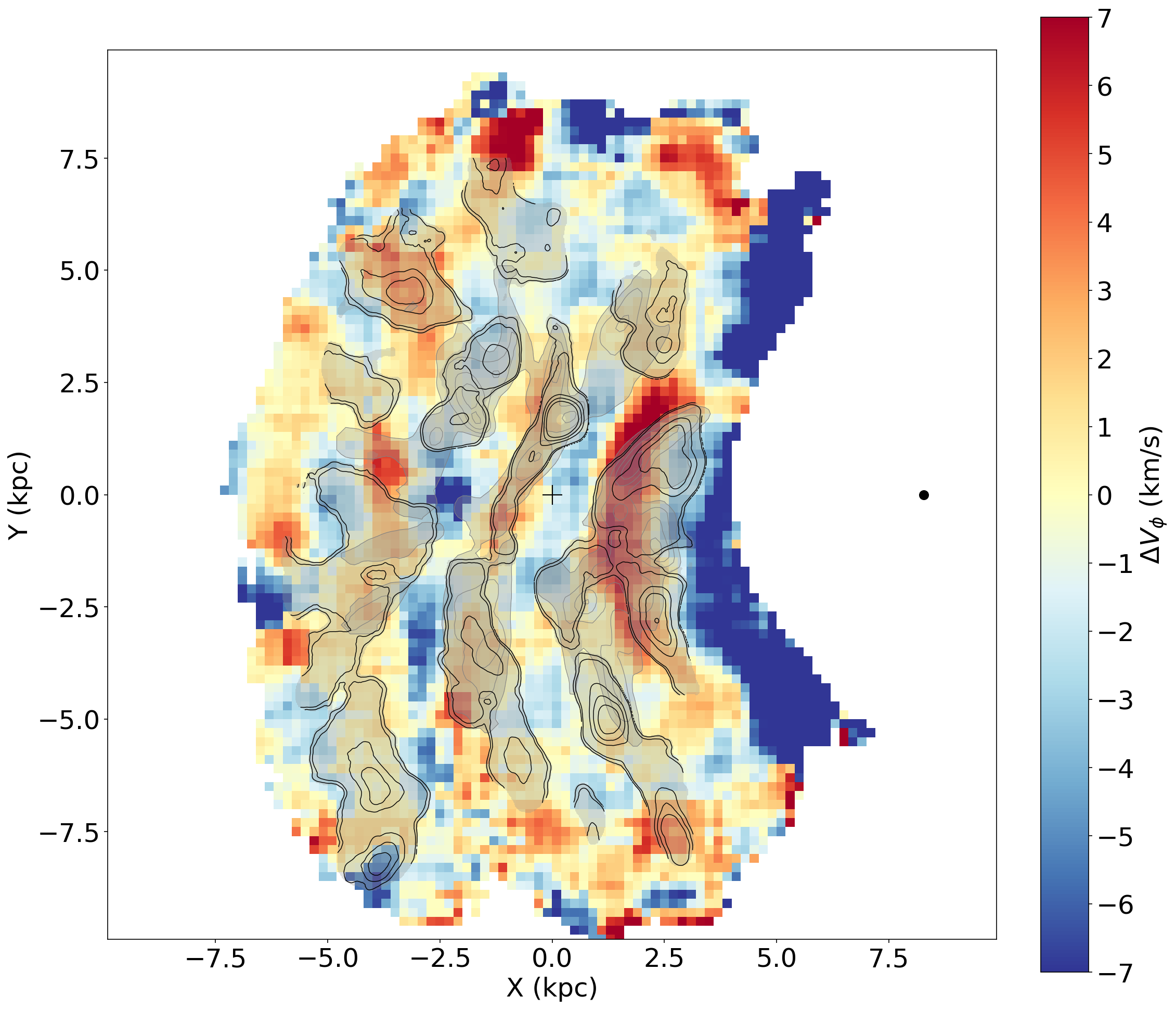}
\caption{ Comparison between the $V_R$ map (upper row) and $\Delta V_{\phi}$ map (bottom row) based on the young giant sample and the spiral arms model from \citet{Reid:2019} (first column), \citet{Drimmel:2025} (second column), and the overdensity maps from young giants \citep{poggio26} and Upper Main Sequence stars \citep{Poggio:2021} (third column).
\label{fig:comparison_VRDeltaVphimaps_young_giants_spiral_arms}}
\end{figure*}

For the young giant sample, we now consider three different models based on young tracers in the Galactic disc: (i) the model from \citet{Reid:2019}, based on masers observations; (ii) the model from \citet{Drimmel:2024}, based on classical Cepheids; (iii) the overdensity maps based on young giant stars from \citet{poggio26} (which is a population similar to the one used to construct the kinematic maps) and from Upper Main Sequence stars (UMS) from \citet{Poggio:2021}. Figure \ref{fig:comparison_VRDeltaVphimaps_young_giants_spiral_arms} shows a comparison between the $V_R$ (upper row) and the $\Delta V_{\phi}$ (bottom row) maps constructed with our young giant sample and the spiral arms model (or maps) mentioned above, from left to right. Overall, no unambiguous correspondence emerges between the observed non-axisymmetric kinematic features and the spiral arm loci, as the degree of alignment depends heavily on which spiral model is adopted. For instance, there is a partial overlap with a positive arch-like feature in $V_R$ in the outer disc and the outer arm from \citet{Reid:2019}; on the other hand, using the spiral structure from \citet{Drimmel:2024} and \citet{poggio26, Poggio:2021} (middle and right panel, respectively), the same arch-like feature in $V_R$ crosses the Perseus and local/Orion arm, without showing a one-to-one overlap.

In an analogous manner, some of the $\Delta V_{\phi}$ features exhibit a partial or total overlap with some spiral arms, depending on the considered model. For instance, the innermost arch-like positive $\Delta V_{\phi}$ feature (at about $X \sim 2$ kpc) partially overlaps with the Sagittarius-Carina arm from \citet{Reid:2019}, and another positive $\Delta V_{\phi}$ feature in the outer disc (at about $X \sim -4$ kpc) partially overlaps with the outer arm from \citet{Reid:2019}. It should be noted that the same $\Delta V_{\phi}$ feature would instead coincide, at least in part, with a different arm (i.e. the Perseus arm) if the spiral arms from \citet{Drimmel:2024} or \citet{poggio26, Poggio:2021} are adopted. With those two latter geometries, the Local/Orion arm coincides with a region of systematic positive $\Delta V_{\phi}$. Hence, the correspondence between the non-axisymmetric streaming motions mapped in this work and the spiral structure of the Milky Way strongly depends on which model (or map) is assumed. It should be noted, however, that there is no \emph{a priori} expectation for what should be observed in our Galaxy. Indeed, the presence or absence of a correspondence between the spiral arms in density and the kinematic features found in this work can provide insights into the dynamical nature of the Milky Way's spiral arms.



\section{Comparison with the Auriga Superstars simulations}
\label{sec:comparison_Auriga}

\subsection{Simulation overview}

We analyse two of the Auriga Superstars simulations presented in \citet{Grand2026}. These are cosmological magnetohydrodynamical zoom-in simulations for the formation of Milky Way-mass galaxies ($1 < M_{200}/[10^{12}\, {\rm M_{\odot}}] < 2$)\footnote{$M_{200}$ is defined as the mass contained inside the radius, $R_{200}$, at which the mean enclosed mass volume density equals 200 times the critical density for closure.}. These halos are drawn from the EAGLE dark matter only simulation of comoving side length 100 cMpc, denoted L100N1504 \cite{SCB15}, and a dark matter particle mass resolution of $1.15\times 10^7$ $\rm M_{\odot}$, which are selected to be relatively isolated at redshift zero. 

The high resolution initial conditions were created using the public Gaussian white noise field realization Panphasia \citep{J13}. The adopted cosmological parameters are $\Omega _m = 0.307$, $\Omega _b = 0.048$, $\Omega _{\Lambda} = 0.693$, $\sigma_8 = 0.8288$, and a Hubble constant of $H_0 = 100\, h\, \rm km \, s^{-1} \, Mpc^{-1}$, where $h = 0.6777$, taken from \cite{PC13}. 
For Auriga Superstars, each dark matter particle and gas cell in the high-resolution region has a mass of $4\times 10^4$ $\rm M_{\odot}$\footnote{This applies to gas cells belonging to the main galaxy; in halos with a mass $< 10^{10} \rm M_{\odot}$ $h^{-1}$ gas cells are refined by a factor of 8 giving a mass resolution of $\sim 5\times 10^3$ $\rm M_{\odot}$.} and $\sim 5\times 10^4$ $\rm M_{\odot}$, respectively, and each star particle has a mass resolution of $\sim 800$ $\rm M_{\odot}$: 64 star particles are created for each cell that is stochastically chosen to form stars \citep[see][for more details]{Pakmor2025b}. The softening length of star and dark matter particles, and the minimum softening for gas cells, is set to 250 cpc $h^{-1}$, with a maximum physical softening of 187 pc. The high (stellar) mass resolution of these simulations is ideal to study and interpret galactic dynamic processes in the cosmological environment. 

The simulations were performed with the magnetohydrodynamic moving-mesh code AREPO \citep{Sp10,PSB15} run with the Auriga galaxy formation model \citep{GGM17}. The main physics modules include: primordial and metal-line radiative cooling and heating from a spatially uniform, redshift-dependent UV background radiation field including self-shielding corrections; a pressurised two-phase model for the interstellar medium (ISM) due to unresolved supernovae with a cold, dense phase and a hot volume-filling phase; stochastic star formation in dense ISM gas above a threshold density of $n = 0.13$ $\rm cm^{-3}$ with a Chabrier initial mass function; stellar evolution with associated mass-loss and chemical enrichment of surrounding gas from asymptotic giant branch (AGB) stars and supernovae Ia and II; an energetic stellar feedback scheme powering galactic-scale gaseous outflows; seeding and growth of supermassive black holes; thermal feedback from active galactic nuclei (AGNs); and magnetic fields seeded uniformly at the starting redshift at a comoving strength of $10^{-14}$ G (equivalent to a physical strength of $1.6\times 10^{-10}$ G).

We study halo 6 and halo 25 of the Auriga Superstars simulations, which have different formation histories and exhibit different types of spiral structure \citep[see][]{Grand2026}. Halo 25 shows a prominent two-armed grand-design spiral structure which emerges as a consequence of the close pericentric passage of a massive companion with a mass ratio of about 1:4 \citep{Gomez2021}. This tidally-induced spiral pattern has a low pattern speed coincident with the inner Lindblad resonance everywhere, and thus is consistent with kinematic density waves. Halo 6 has a quieter late-time evolution with no such massive flyby. This galaxy shows a more complex, broken spiral structure that is lower in amplitude compared to halo 25. The dynamical evolution of these spiral arms suggests that they are transient features that appear to rotate with the disc material in the outer disc but exhibit density wave-like behaviour at intermediate radii. We also note that Halo 6 has been shown to have some analogous properties to the Milky Way \citep[e.g.][]{GGM17,Monachesi2019}, most notably a similar disc size \citep{2024MNRAS.531.4108K}, which further motivates the choice of this halo for our simulation comparison. 

Below, we compare the peculiar velocity maps predicted by these simulations to the DR4 maps in terms of their amplitude, radial wavelength, and overall coherence.

\begin{figure*}[ht!]
\centering
\includegraphics[width=0.49\textwidth]{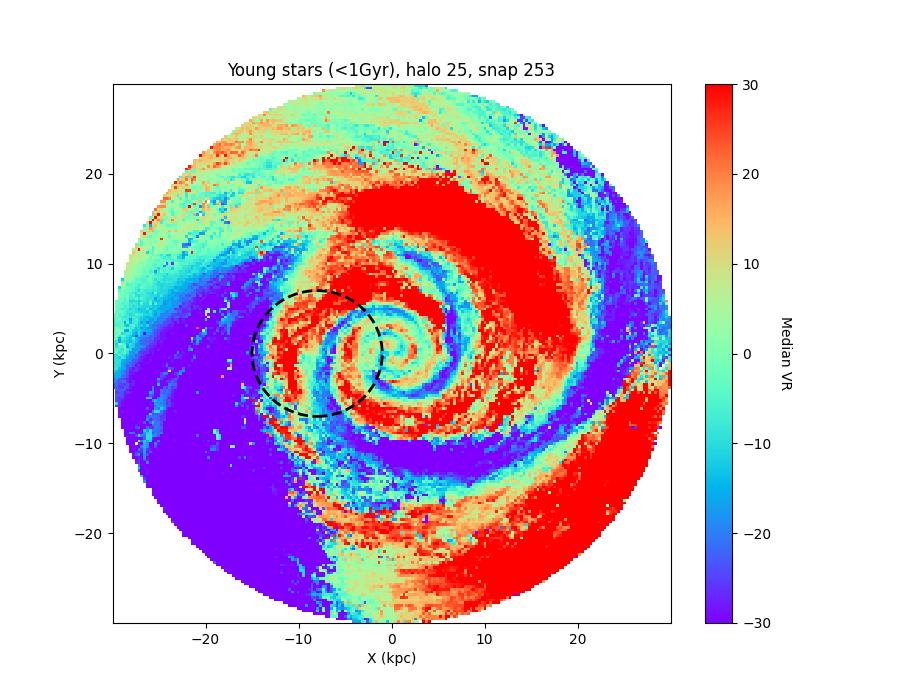}
\includegraphics[width=0.49\textwidth]{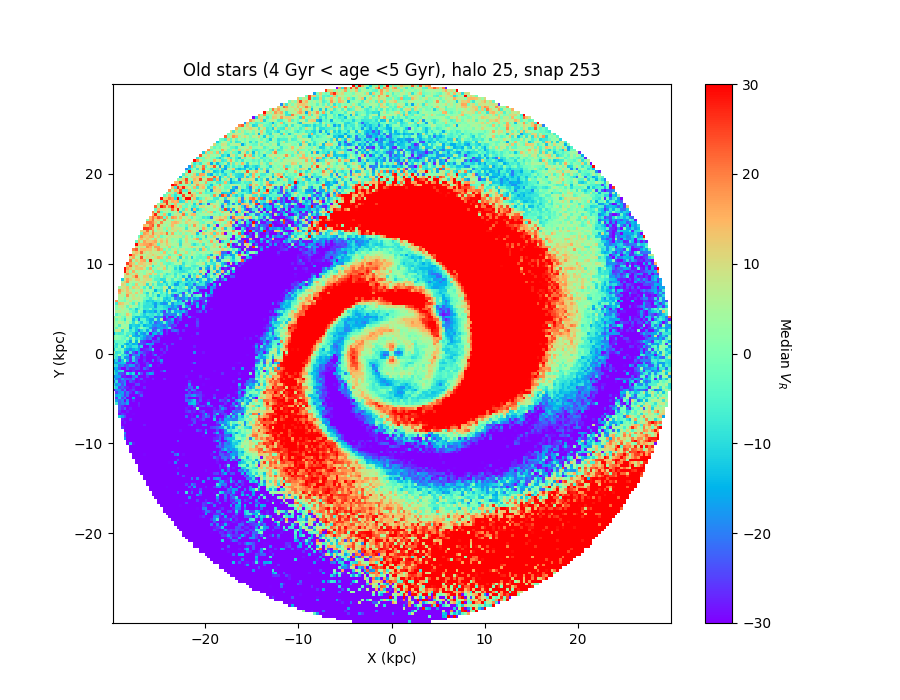}
\includegraphics[width=0.49\textwidth]{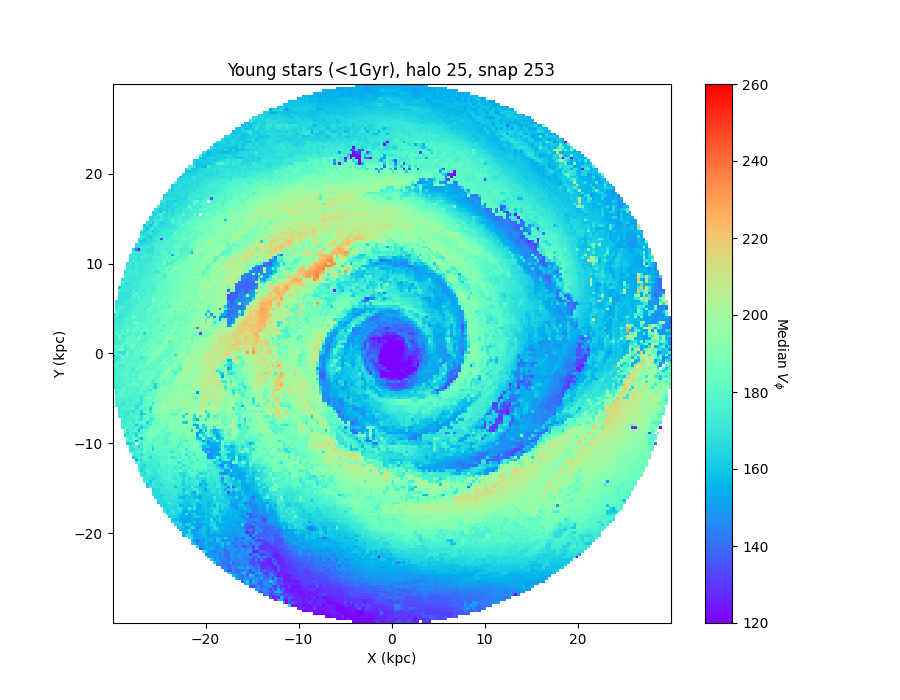}
\includegraphics[width=0.49\textwidth]{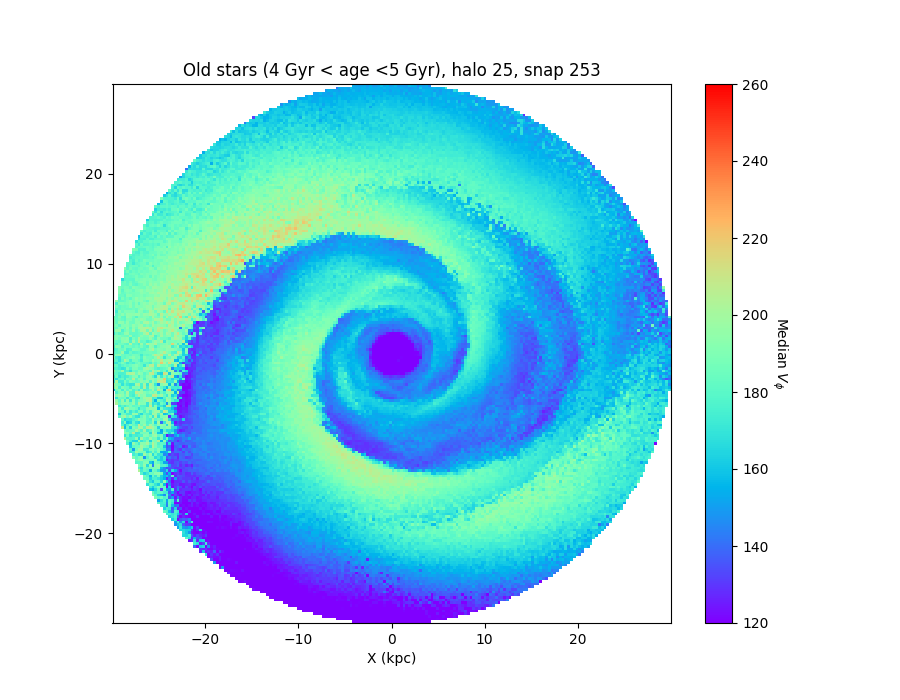}
\caption{ Median $V_R$ (top row) and $V_{\phi}$ (bottom row) maps for young (left column) and old (right column) stars in Halo 25. In the upper left panel, the dashed circle indicates the approximate coverage of our datasets (roughly 7 kpc in heliocentric distance), centered on an arbitrarily selected Sun-like location within the Galactic disc. 
\label{fig:velocity_maps_halo25}}
\end{figure*}

\begin{figure*}[ht!]
\centering
\includegraphics[width=0.49\textwidth]{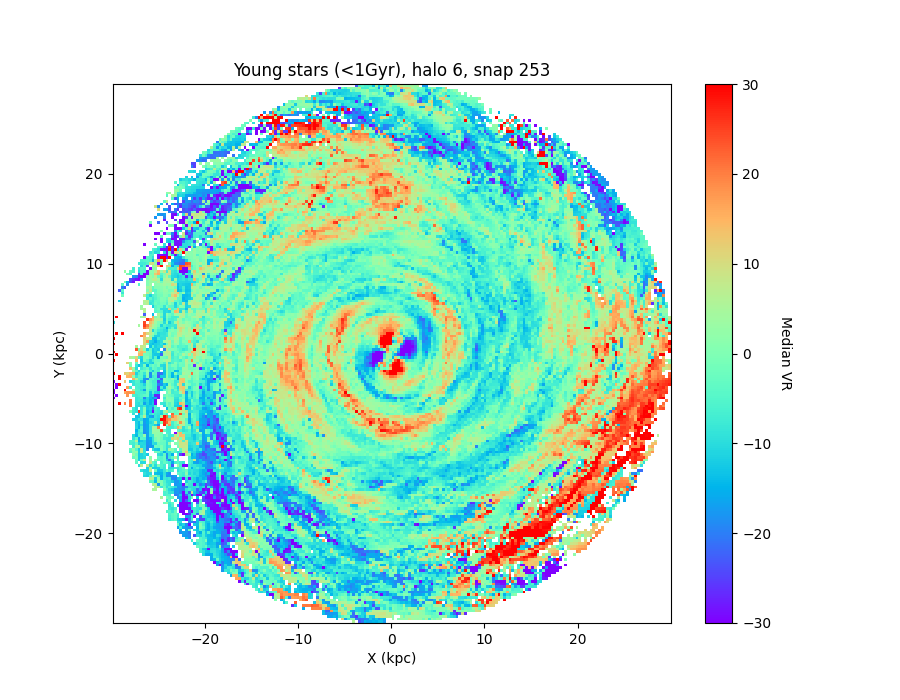}
\includegraphics[width=0.49\textwidth]{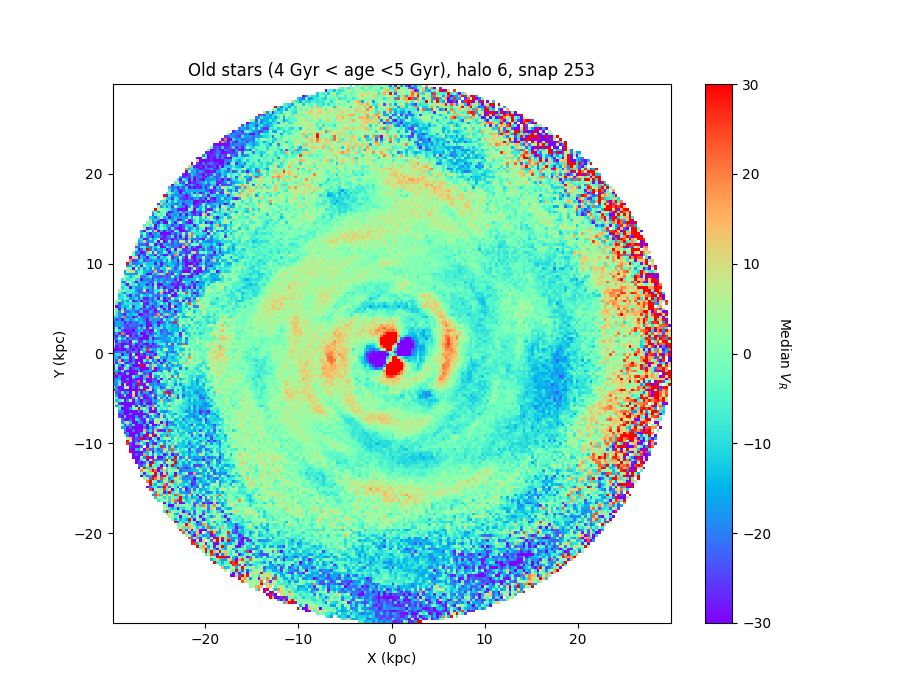}
\includegraphics[width=0.49\textwidth]{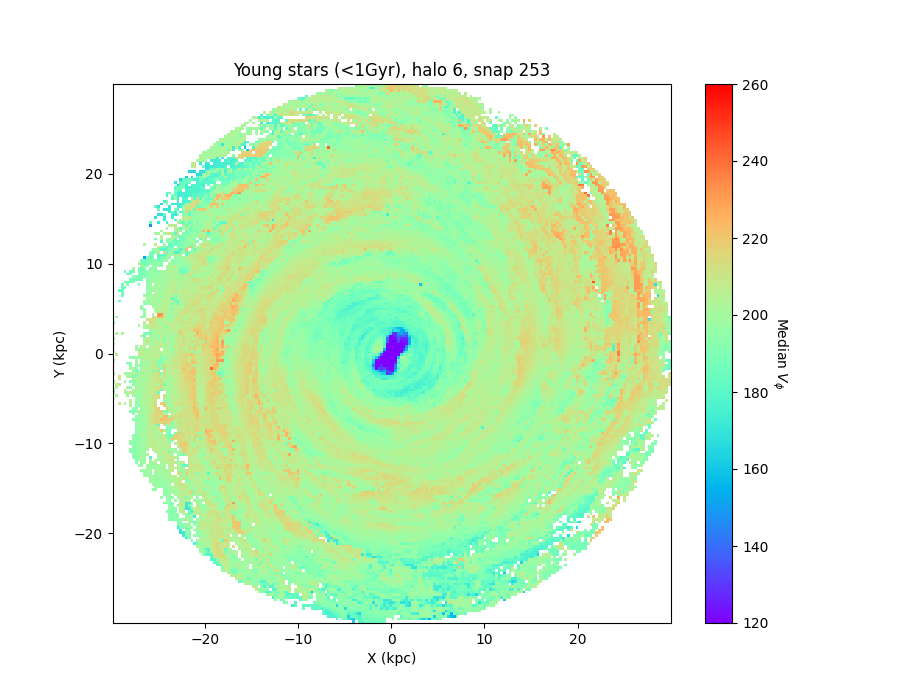}
\includegraphics[width=0.49\textwidth]{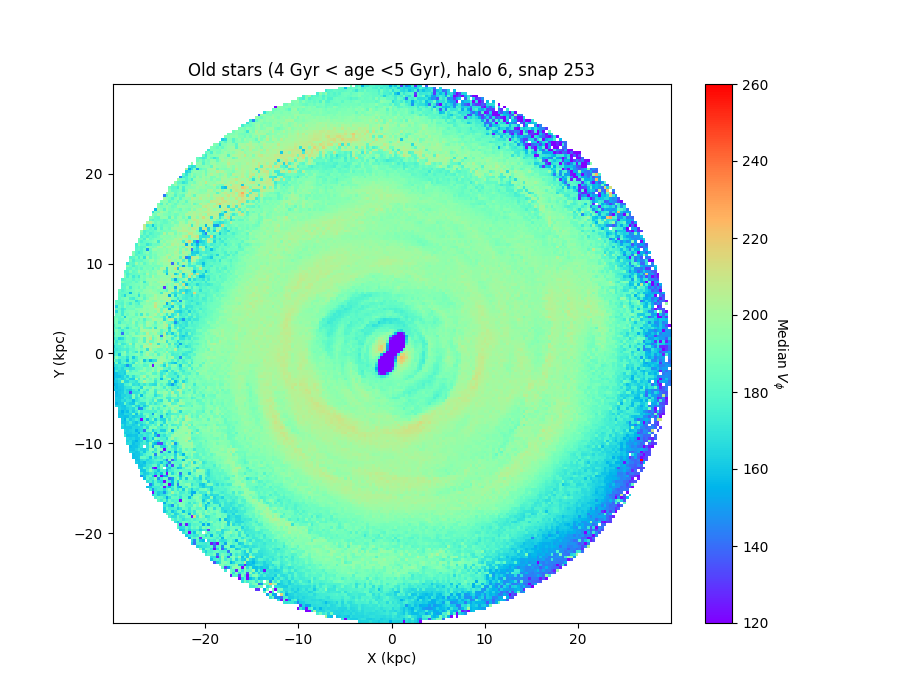}
\caption{ Median $V_R$ (top row) and $V_{\phi}$ (bottom row) maps for young (left column) and old (right column) stars in Halo 6.
\label{fig:velocity_maps_halo6}}
\end{figure*}

\subsection{Comparison between the Auriga Superstars and Gaia DR4 kinematic maps }

Due to their different formation histories, the stellar velocity fields of Halo 6 and Halo 25 from the Auriga Superstars simulations exhibit different kinematic properties. Figure \ref{fig:velocity_maps_halo25} shows the maps of the median $V_R$ and $V_{\phi}$ for Halo 25, using young ($< 1$ Gyr) and old (between 4 and 5 Gyrs) star particles, binned into 300 pc $\times$ 300 pc grid cells. The presence of the prominent grand-design two-armed spiral structure is clearly reflected in the $V_R$ and $V_{\phi}$ maps for both populations. The radial and peculiar azimuthal velocity fields associated with these well-defined coherent features have amplitudes of $\sim30$ $\rm km \, s^{-1}$, notably larger than those of the Gaia DR4 maps presented in the previous section. The maps show that the spiral-like velocity patterns have a radial wavelength of $\sim10$ kpc or more -- far longer than the DR4 counterparts. 

On the other hand, the $V_R$ and $V_{\phi}$ maps obtained for Halo 6, shown in Figure \ref{fig:velocity_maps_halo6}, show more fragmented features (compared to Halo 25) with notably smaller amplitudes of up to $\sim 10 \rm km \, s^{-1}$ and shorter radial wavelengths. We see that features are generally shaper for the younger stellar population ($\rm age/Gyr<1$) compared to the older stellar population ($4< \rm age /Gyr < 5$) for both $V_R$ and $V_{\phi}$ maps. This is likely because the younger population has relatively colder kinematics inherited from their parent gas cells, which makes them more susceptible to non-axisymmetric forces. While the young stars in the Gaia DR4 maps may be patchier compared to the Halo 6 maps, the scales and amplitude of the coherent arch-like features of the latter are similar to those observed in the Gaia DR4 maps. In particular, we analyse the radial profiles of $V_{\phi}$ and $V_{R}$ in Halo 6 (by making plots analogous to figures~\ref{fig:azimuthal_slices_Vphi_vs_R} and ~\ref{fig:azimuthal_slices_VR_vs_R}, not shown) and find that the arches have amplitudes of a few $\rm km \, s^{-1}$ with a radial wavelength of $\sim 2$ kpc, in excellent agreement with DR4.

\section{Discussion}

Mapping streaming motions in the individual velocity components, especially their amplitudes and radial wavelengths across the disc, can can be informative about the underlying dynamical mechanisms responsible for these features \citep{2015MNRAS.453.1867G}. Using APOGEE red clump stars and line-of-sight velocities alone, \cite{bovy2015} showed that the power spectrum of the residual velocity field peaks on large physical scales ($\sim$3 kpc) with an amplitude of about 11 km/s. On smaller sub kiloparsec scales the power was consistent with noise indicating that significant streaming motion occurs on scales much larger than the solar neighbourhood. With \gedr3 and a much larger sample, \cite{Khanna:2023} measured peak power amplitudes of ($\Delta V_R,\Delta V_\phi$)=(8.5,4.2) km/s in the Galactic midplane ($|Z|<0.25$ kpc) finding characteristic scales (radial wavelengths) of $\sim$ 2 kpc in $\Delta V_\phi$ and slightly larger around $\sim$ 3 kpc in $\Delta V_R$. Using \gdr3, \citet{GaiaCollDrimmel:2023} mapped the three-dimensional velocity field of the Galaxy, detecting the large-scale kinematic signature of the bar in the inner disc, as well as evidence of streaming motions in the outer disc that might be associated with
spiral arms or bar resonances in the $V_R$ map.

In this study, we present kinematic maps of the in-plane stellar motions within the Galactic disc based on the \gdr4 dataset. We found that the azimuthal velocity maps $V_{\phi}$ exhibit remarkable features, apparent as systematic large-scale coherent oscillations with an amplitude of $\sim$ 5 km/s, and with a radial spacing of approximately $\sim 2$ kpc. In the following, we discuss the expected impact of observational uncertainties (Section \ref{subsec:observational_uncertainties}) and the implications of the results obtained in this work (Section \ref{subsec:implications}).

\subsection{Impact of observational uncertainties} \label{subsec:observational_uncertainties}

To assess the impact of observational uncertainties on our maps, we analyzed synthetic $V_R$ and $V_{\phi}$ maps constructed from a mock catalog, similar to the approach adopted by \citet{khanna26, GaiaCollDrimmel:2023}. For simplicity, we generated a mock catalog of $\sim$ 4 million stars distributed uniformly across a flat ($Z=0$) XY-plane within a heliocentric radius of 8 kpc. We modeled the disc kinematics simply by assuming zero mean radial motions ($\overline{V}_R$=0 km/s) and set the mean azimuthal velocity profile $\overline{V}_{\phi}(R)$ to follow the RGB rotation curve from \cite{GaiaCollDrimmel:2023}. We intentionally adopt a simple kinematic model to easily isolate features potentially introduced by observational uncertainties and systematics. The Galactocentric velocity components $V_R, V_{\phi}$ are then sampled from normal distributions, with intrinsic velocity dispersion profile consistent with \citet{GaiaCollDrimmel:2023}. After computing the intrinsic velocities of the mock stars, we generate mock observations by perturbing the \emph{true} mock stars with random errors based on the median uncertainties of our pre-selected RGB sample in DR4: $\sigma_{\varpi} = 0.015$ mas for the parallax, $\sigma_{\mu_{\alpha}} = \sigma_{\mu_{\delta}} = 0.008$ mas/yr for the proper motions, $\sigma_{V_{LOS}} = 1.4$ km/s for the line-of-sight velocity. We then construct $V_R$, $V_{\phi}$ maps using the mock observations, and verify that the process does not induce any significant systematic biases. 

As expected, we find patterns appearing near the boundaries (approximately $> 8$ kpc in heliocentric distance) of the observed mock maps, which naturally require careful interpretation. However, the obtained maps are robust within the core region covered by our dataset (i.e., within $6-7$ kpc of the Sun). Since no significant artifacts arise in the mock $V_{\phi}$ maps, the enhancements and dips detected here in the observational data are expected to be genuine physical structures rather than systematic in origin.


\subsection{Implications} \label{subsec:implications}

Our comparisons between the \gdr4 velocity maps and the Auriga Superstars simulations potentially provide an indication for the nature of spiral arms in the Local Vicinity of the Milky Way; \citet{Grand2026} found contrasting spiral behaviour in Halo 6 and Halo 25. In particular, the spiral arms in halo 6 show evidence of a hybrid nature characterised by dynamic, transient behaviour in the outer galaxy and density wave-like behaviour in the inner galaxy. The good (quantitative) agreement in amplitude and radial scale of the velocity maps between Halo 6 and DR4 indicate that this hybrid spiral nature may operate in the Milky Way. This is consistent with the recent work of \citet{2026arXiv261206229F}, who found support for this scenario in the vertex deviation maps of young giants using Gaia DR4 data. However, we caveat that the bar likely has an impact on these velocity maps as well as the spiral arms, and that it is important to note that the properties of the bar in Halo 6 are not tuned to match those of the Milky Way's bar (such tuning is not possible in cosmological simulations). Nevertheless, the comparisons between these two simulated halos and the Milky Way reveal a clear preference for Halo 6, given that the two simulations predict such different velocity maps.

The maps obtained with Gaia DR4 were also compared to the position of the Milky Way's spiral structure. However, there is currently no consensus on the exact geometry of the Galactic spiral arms, as different tracers and models yield diverse orientations, pitch angles, and number of spiral arms. Consequently, the degree of alignment between the kinematic features observed in this work and the spiral arm loci varies substantially depending on the model or map adopted. Nevertheless, the loci of spiral arms with respect to planar streaming motions has been linked to the nature of the spiral structure \citep[e.g.][]{Baba2013,Kawata2014,Roca-Fabrega:2014,monari2016}, although the peculiar velocity vector at a given position from the spiral locus may evolve as spirals grow and decay \citep[e.g.][]{Funakoshi2024}. In the simulations analyzed here, arch-like features in the kinematic maps do not everywhere align with the spiral arm over-density in the same way. Moreover, these peculiar velocity fields may reveal the dynamical influence of the bar \citep[see e.g.][]{Fragkoudi2019} and even perturbations like the passage of a satellite galaxy. 


\section{Summary and future prospects}

In this work, we construct kinematic maps of the in-plane stellar motions in the Galactic disc using two samples of old and young giant stars from Gaia DR4. Both samples exhibit clear signatures of streaming motions, some of which previously reported in Gaia DR3 \citep[see for example][]{GaiaCollDrimmel:2023}, and others newly identified in this work. We detected coherent, large-scale arch-like structures in the maps of the azimuthal velocity $V_{\phi}$ in the Galactic plane, which to our knowledge have never been shown before. The observed $V_{\phi}$ features are characterized by systematic amplitude variations of approximately $\sim$ 5 km/s, have a typical radial wavelength of $\sim$ 2 kpc, and span at least 4 to 8 kpc in length. 

We compared the Gaia DR4 maps with two Milky Way-like galaxies from the Auriga Superstars simulations: one with a strong late-time interaction producing large-scale kinematic density waves; and the other with a relatively quiet late-time evolution exhibiting fragmented spiral arms that have a hybrid and transient dynamic/density wave-like nature. We found that the amplitude and radial wavelength of the velocity fields in the latter are in excellent agreement with the Gaia DR4 maps, whereas the amplitudes and wavelengths of the former are far larger than observed. 

The maps presented in this work provide an initial overview of the in-plane stellar motions in the Galactic disc using Gaia DR4 data. In the future, we plan to expand this over larger areas of the Galactic disc, with a quantitative analysis of more extended stellar samples. Moreover, this work considers a comparison with only two simulated Milky Way-like galaxies. Expanding the sample to include additional simulations would allow us to explore a wider variety of formation histories, spiral arm dynamics, and bar-induced effects. Future observational data, including Gaia Data Release 5 and spectroscopic surveys such as WEAVE/4MOST \citep{2019Msngr.175....3D,2024MNRAS.530.2688J}, combined with comparisons against diverse simulations, will be key to advancing our understanding of stellar motions in the Galactic disc, and placing tighter constrains on how the Milky Way's non-axisymmetric structures influence the evolution of the Galaxy.

\begin{acknowledgements}

EP and RD are supported in part by the Italian Space Agency (ASI) through contract 2018-24-HH.0 and its addendum 2018-24-HH.1-2022 to the National Institute for Astrophysics (INAF).

SK \& RD acknowledge support from the European Union's Horizon 2020 research and innovation program under the GaiaUnlimited project (grant agreement No 101004110). SK acknowledges use of the INAF PLEIADI@IRA computing resources. RB is supported by the SNSF through the Ambizione Grant PZ00P2-223532. FF is supported by a UKRI Future Leaders Fellowship (grant no. MR/X033740/1). FAG acknowledges support from the ANID BASAL project FB210003, from the ANID FONDECYT Regular grant 1251493 and from the HORIZON-MSCA-2021-SE-01 Research and Innovation Programme under the Marie Sklodowska-Curie grant agreement number 101086388. RJJG acknowledges support from an STFC Ernest Rutherford Fellowship (ST/W003643/1). 
FvdV is supported by a Royal Society University Research Fellowship (URF\textbackslash R\textbackslash 241005).
This work has made use of data from the European Space Agency (ESA) mission
\gaia\ (\url{https://www.cosmos.esa.int/gaia}), processed by the \gaia\
Data Processing and Analysis Consortium (DPAC,
\url{https://www.cosmos.esa.int/web/gaia/dpac/consortium}). Funding for the DPAC
has been provided by national institutions, in particular the institutions
participating in the \gaia\ Multilateral Agreement.

\end{acknowledgements}


\bibliographystyle{aa} 
\bibliography{mybib} 
   

\begin{appendix}

\section{Alternative selection and estimated distances for the old and young giant sample} \label{appendix_alternative_sample}

\begin{figure*}[ht!]
\centering
\includegraphics[width=0.49\textwidth]{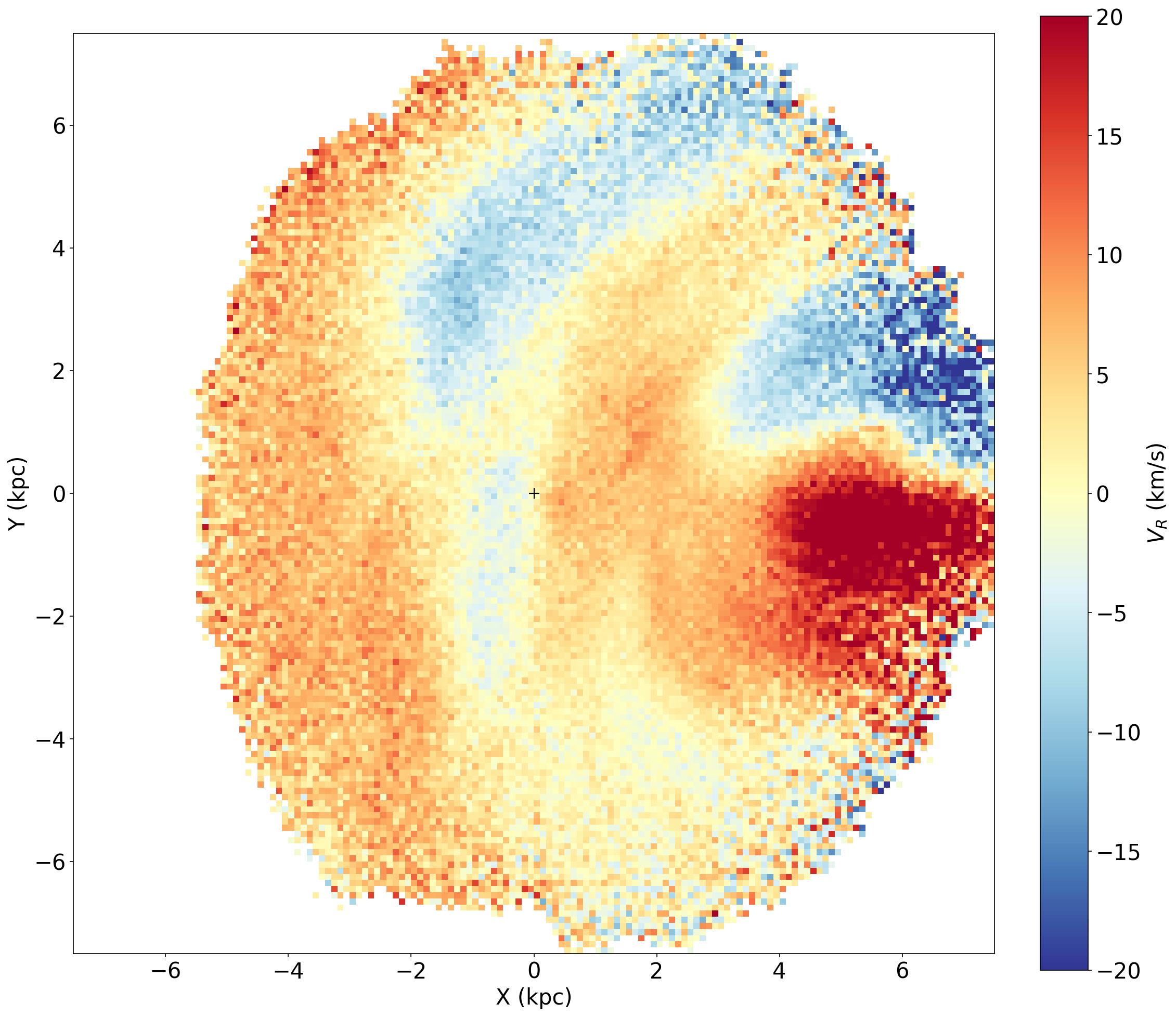}
\includegraphics[width=0.49\textwidth]{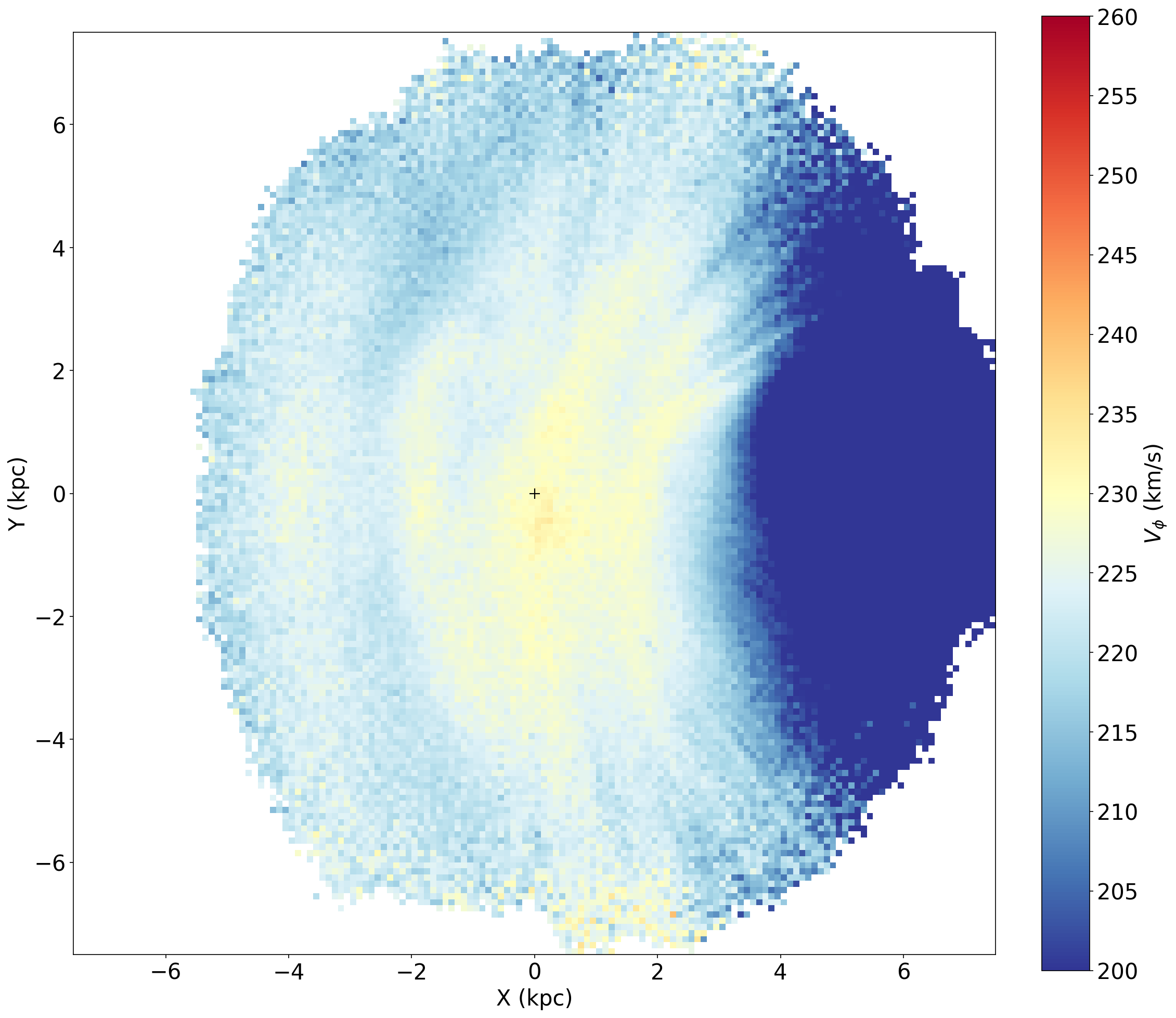}
\caption{ Same as Figure \ref{fig:kinematic_maps_old_giants}, but now using the alternative sample selection and different estimated distances, as explained in the text.
\label{fig:VRVphimaps_APgaiasourcesel_correctedplx_dist1overplx}}
\end{figure*}

\begin{figure*}[ht!]
\centering
\includegraphics[width=0.49\textwidth]{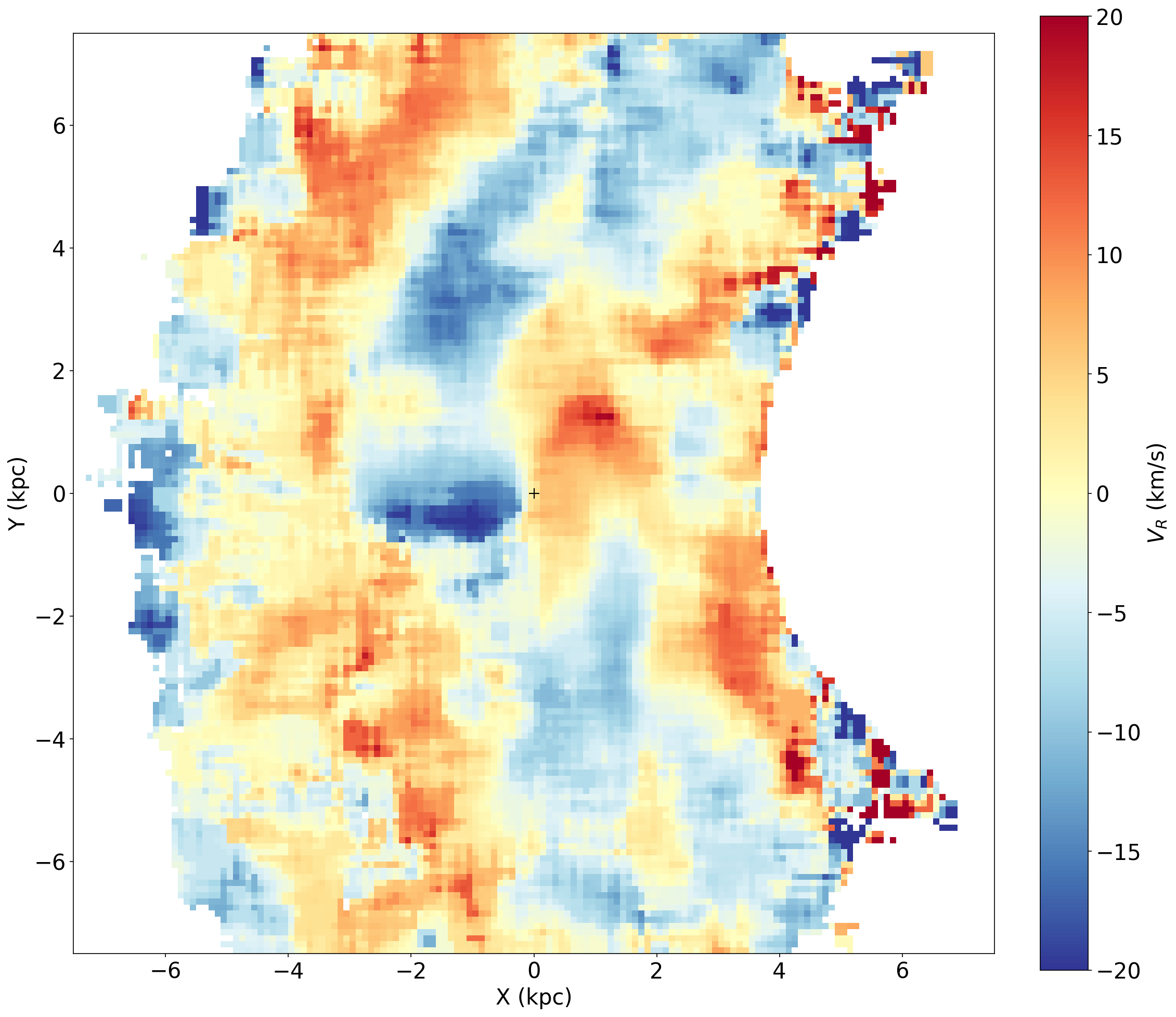}
\includegraphics[width=0.49\textwidth]{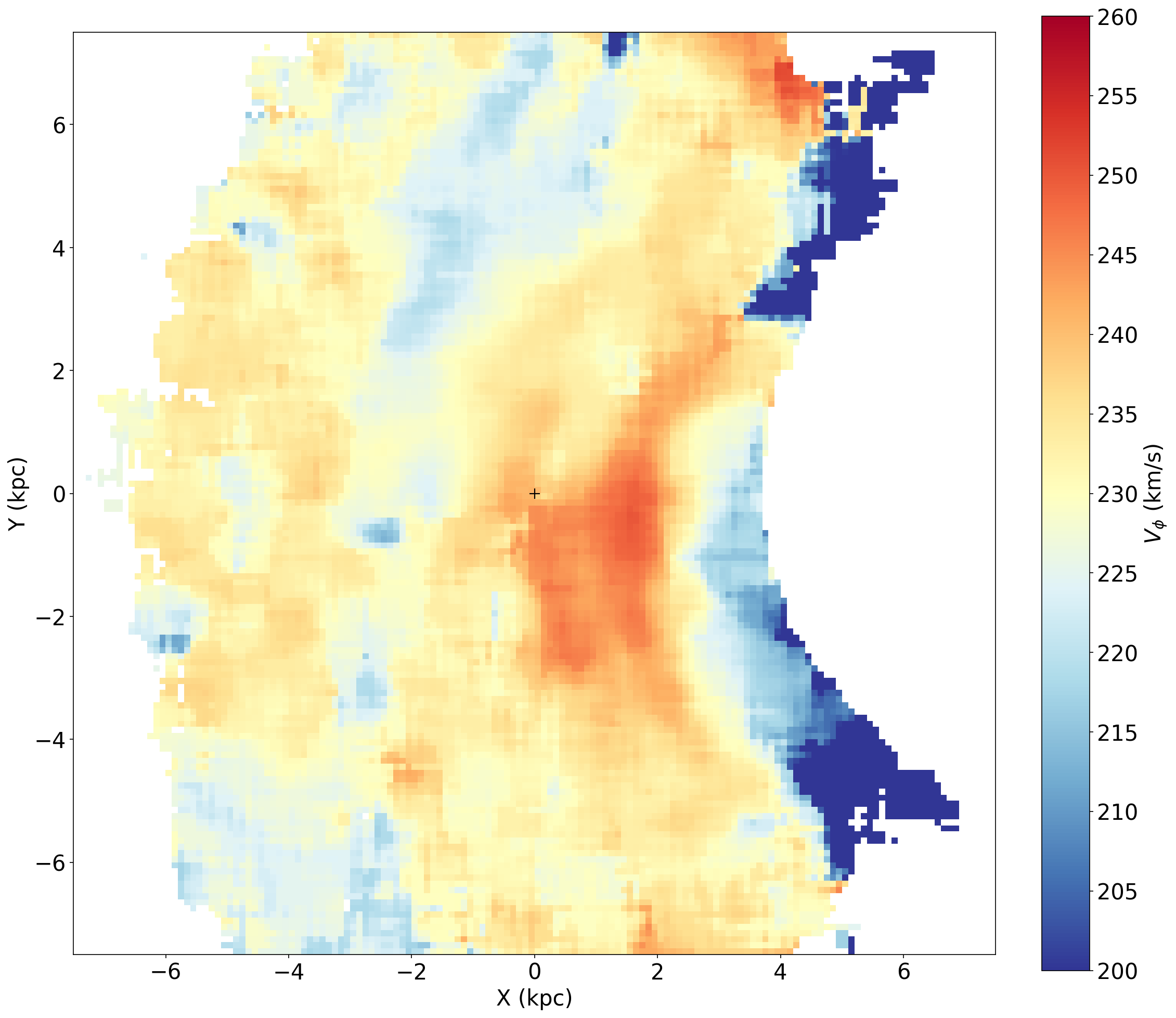}
\caption{ Same as Figure \ref{fig:kinematic_maps_young_giants}, but now using the alternative sample selection and different estimated distances, as explained in the text.
\label{fig:VRVphimaps_younggiants_APgaiasourcesel_correctedplx_dist1overplx}}
\end{figure*}

To test the robustness of the kinematic maps presented in Section \ref{sec:results}, we perform again the selection of our samples following the procedure outlined in Section \ref{sec:data}, but now using the astrophysical parameters \texttt{teff}, \texttt{logg}, and \texttt{mh} published in the \texttt{gaia\_source} table available in the Gaia Archive. Moreover, individual distances were now computed as the inverse of the parallax, after applying the parallax bias correction recommended by \citet{Lindegren:2026}. Figure \ref{fig:VRVphimaps_APgaiasourcesel_correctedplx_dist1overplx} and Figure \ref{fig:VRVphimaps_younggiants_APgaiasourcesel_correctedplx_dist1overplx} show the obtained results for the old and young giant sample, respectively, which are consistent with the maps presented in the main text.

\section{Azimuthal slices of $V_R$ vs. $L_Z$ \label{appendix_VR_vs_Lz}}

\begin{figure}[ht!]
\centering
\includegraphics[width=0.49\textwidth]{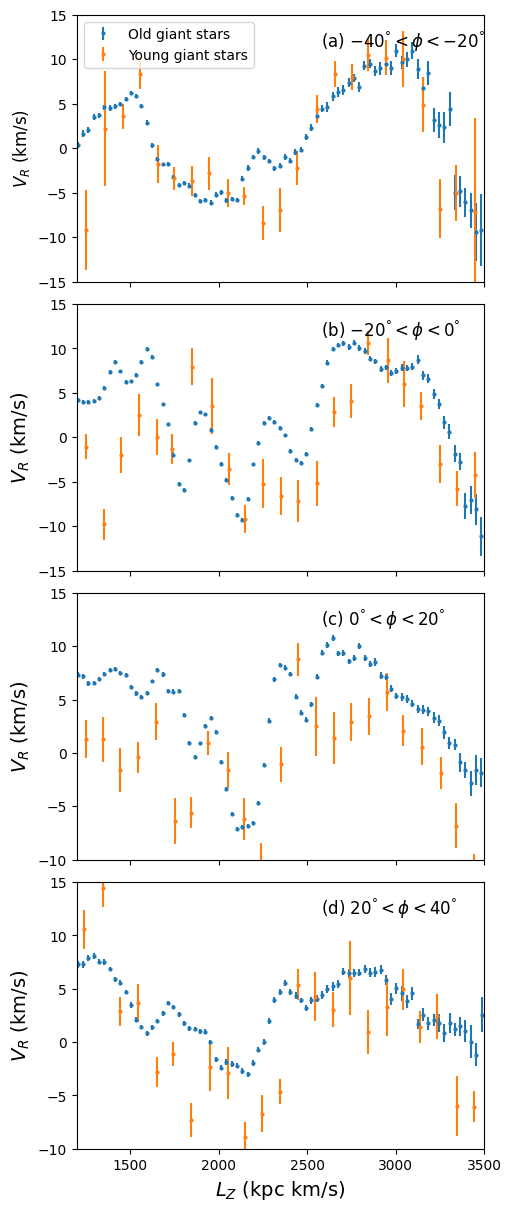}
\caption{ Same as Figure \ref{fig:azimuthal_slices_VR_vs_R}, but now binning in angular momentum $L_Z$ instead of Galactocentric radius R.
\label{fig:azimuthal_slices_VR_vs_Lz}}
\end{figure}

Figure \ref{fig:azimuthal_slices_VR_vs_Lz} shows the median radial velocity $V_R$ as a function of angular momentum $L_Z$, using non-overlapping bins of 30 km/s kpc width for the old giant sample, and 100 km/s kpc for the young giant sample.

\end{appendix}

\end{document}